\documentclass[11pt]{article}
\usepackage[T1]{fontenc}
\usepackage[utf8]{inputenc}
\usepackage{amsmath,amssymb,amsthm,bm}
\usepackage{graphicx}
\usepackage[a4paper,margin=2.5cm]{geometry}
\usepackage[colorlinks=true,linkcolor=blue,citecolor=blue,urlcolor=blue]{hyperref}
\numberwithin{equation}{section}
\newtheorem{teo}{Theorem}
\newtheorem{cor}{Corollary}
\newtheorem{prp}{Proposition}
\theoremstyle{remark}
\newtheorem{rem}{Remark}
\newenvironment{proofn}{\begin{proof}}{\end{proof}}

\def\ds{\displaystyle}
\newcommand{\figplace}[2]{\includegraphics[#2]{#1}}
\title{The Discriminant Surface of the Integrable\\
Kovalevskaya--Goryachev--Chaplygin--Yehia Case\\ in Rigid Body Dynamics}
\author{Pavel E. Ryabov\thanks{Financial University under the Government of the
Russian Federation, Leningradsky prosp. 49, Moscow, 125993 Russia; Moscow
Institute of Physics and Technology (National Research University),
Institutskiy per. 9, Dolgoprudny, Moscow Region, 141701 Russia. E-mail:
PERyabov@fa.ru, ryabov.pe@mipt.ru}
\and
Stanislav S. Nikolaenko\thanks{Moscow Institute of Physics and Technology
(National Research University), Institutskiy per. 9, Dolgoprudny, Moscow Region,
141701 Russia. E-mail: nikolaenko.s@phystech.edu}}
\date{}
\begin{document}
\maketitle
\begin{abstract}
We study the integrable Kovalevskaya--Goryachev--Chaplygin--Yehia case of
rigid body dynamics at the zero value of the area integral. This system is a
six-parameter family of Hamiltonian systems with two degrees of freedom which
are completely integrable in the Liouville sense and possess an additional
first integral of degree four. For the first time, an explicit
parametrization of the discriminant surface of the algebraic curve defined by
the $L$--$A$ pair found by A.\,V.\,Tsiganov is constructed. On the basis of
this parametrization, all known particular cases of the family are treated
in a unified way, and invariant critical subsystems are singled out, i.e.,
integrable systems with one degree of freedom obtained by restricting the
original Hamiltonian system to invariant subsets of the critical set of the
momentum map. In the Kovalevskaya--Chaplygin--Yehia case with the center of
mass on an axis of the quadratic potential, critical subsystems are found
over all four components of the discriminant set and are integrated in
elliptic quadratures; one of them generalizes the solution of
E.\,I.\,Kharlamova and P.\,V.\,Kharlamov to the case of a quadratic potential.
In the general Kovalevskaya--Chaplygin--Goryachev--Yehia case, an invariant
critical manifold corresponding to one of the components of the discriminant
set is found, and the motion on it is reduced to elliptic quadratures.
\end{abstract}



\section{Introduction}

\begin{figure}[!ht]
  \centering
  \begin{minipage}[b]{0.40\textwidth}\centering
    \figplace{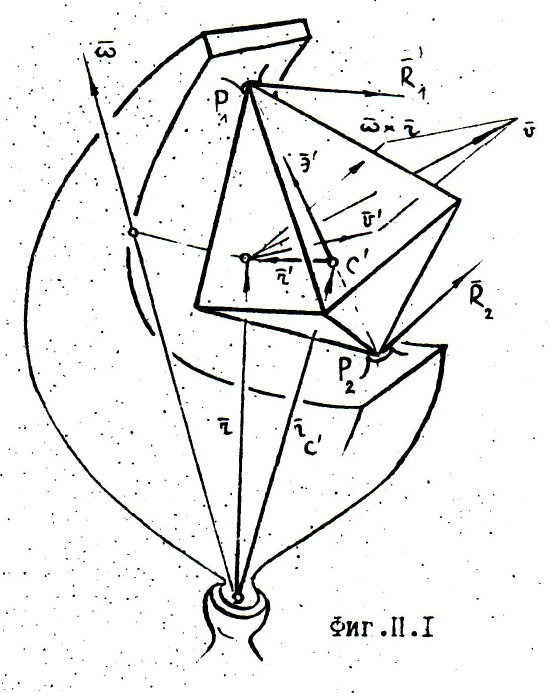}{height=8cm}\\[1mm] (a)
  \end{minipage}\hfill
  \begin{minipage}[b]{0.58\textwidth}\centering
    \figplace{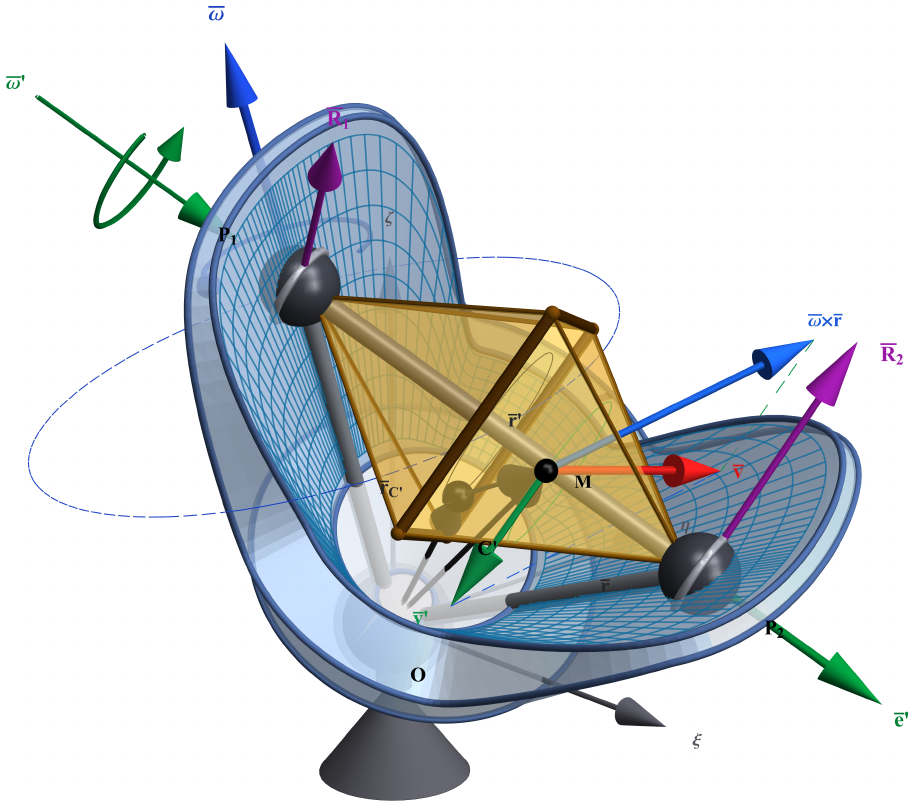}{height=8cm}\\[1mm] (b)
  \end{minipage}
  \caption{(a) Scheme of a gyrostat (after P.\,V.\,Kharlamov~\cite{KharlamovPV1965});
  (b) model of the Kovalevskaya\,--\,Chaplygin\,--\,Goryachev\,--\,Yehia gyrostat.}
  \label{figGyro}
\end{figure}

The problem of motion of a rigid body about a fixed point occupies an
important place in analytical rigid body dynamics. It is described by the
system of six differential equations
\begin{equation}\label{eq1_01}
 \dot{\boldsymbol M}={\boldsymbol M}\times\frac{\partial H}{\partial{\boldsymbol
M}}+ {\boldsymbol\alpha}\times\frac{\partial H}{\partial{\boldsymbol\alpha}},\qquad
\dot{\boldsymbol \alpha}={\boldsymbol\alpha}\times\frac{\partial
H}{\partial{\boldsymbol M}}.
\end{equation}
Here $\boldsymbol\alpha=(\alpha_1,\alpha_2,\alpha_3)$ is the unit vertical
vector and $\boldsymbol M=(M_1,M_2,M_3)$ is the total angular momentum with
respect to the fixed point, both written in the body frame. The mechanical
system under consideration is a gyrostat, i.e., a rigid body (the carrier)
containing a rotor that rotates uniformly about an axis fixed in the carrier,
or, equivalently, a rigid body with cavities completely filled with an ideal
liquid in vortex motion~\cite{Zhukovsky1885}; see
also~\cite{LeviCivita1951,KharlamovPV1965}. The angular momentum $\boldsymbol M$
is the sum of the angular momentum of the carrier and the constant gyrostatic
momentum, which in our setting is directed along the axis of dynamical
symmetry. A scheme of a gyrostat taken from the lectures of
P.\,V.\,Kharlamov~\cite{KharlamovPV1965} is shown in Fig.~\ref{figGyro}a, and
the model of the Kovalevskaya\,--\,Chaplygin\,--\,Goryachev\,--\,Yehia gyrostat
considered in this paper is shown in Fig.~\ref{figGyro}b. The principal moments
of inertia of the system satisfy the Kovalevskaya conditions $A=B=2C$ (below
$C=1$). It is convenient to introduce the angular velocity vector of the
carrier $\boldsymbol\omega=\partial H/\partial\boldsymbol M$, whose components
are related to the angular momentum by
\begin{equation}\label{intro_M_omega}
M_1=2\omega_1,\qquad M_2=2\omega_2,\qquad M_3=\omega_3+\lambda,
\end{equation}
where the parameter $\lambda$ is the projection of the constant gyrostatic
momentum onto the axis of dynamical symmetry. Below we use both sets of
variables depending on the context.

In the variables $(\boldsymbol M,\boldsymbol\alpha)$ the Lie\,--\,Poisson
bracket on $e(3)^*$ has the classical form
\begin{equation}\label{intro_bracket_M}
\{M_i,M_j\}=\varepsilon_{ijk}M_k,\qquad \{M_i,\alpha_j\}=\varepsilon_{ijk}\alpha_k,\qquad
\{\alpha_i,\alpha_j\}=0.
\end{equation}
In the variables $(\boldsymbol\omega,\boldsymbol\alpha)$ (taking
\eqref{intro_M_omega} into account) the structure matrix takes the form
\begin{equation}\label{intro_bracket_omega}
\left(
\begin{array}{cccccc}
    0 & \frac{1}{4}(\omega_3+\lambda) & -\omega_2 & 0 & \frac{\alpha_3}{2} & -\frac{\alpha_2}{2} \\[1mm]
    -\frac{1}{4}(\omega_3+\lambda) & 0 & \omega_1 & -\frac{\alpha_3}{2} & 0 & \frac{\alpha_1}{2} \\[1mm]
    \omega_2 & -\omega_1 & 0 & \alpha_2 & -\alpha_1 & 0 \\[1mm]
    0 & \frac{\alpha_3}{2} & -\alpha_2 & 0 & 0 & 0 \\[1mm]
    -\frac{\alpha_3}{2} & 0 & \alpha_1 & 0 & 0 & 0 \\[1mm]
    \frac{\alpha_2}{2} & -\frac{\alpha_1}{2} & 0 & 0 & 0 & 0
\end{array}
\right).
\end{equation}
The phase space carries two Casimir functions which define the symplectic
leaves:
\begin{equation}\label{intro_casimir}
\Gamma=\boldsymbol\alpha^2 = a^2,\qquad
L=\frac{1}{2}{\boldsymbol M}\cdot{\boldsymbol\alpha}
=\omega_1\alpha_1+\omega_2\alpha_2+\frac{1}{2}(\omega_3+\lambda)\alpha_3=\ell.
\end{equation}

In the natural variables $\bm M$ and $\bm\alpha$ the Hamiltonian in its
general form can be written as
\begin{equation}\label{eq1_1}
H = \frac{1}{4}(M_1^2 + M_2^2) + \frac{1}{2}(M_3 - \lambda)^2 + c_1 \alpha_1 + c_2 \alpha_2
 + c_3 (\alpha_1^2 - \alpha_2^2) + 2 c_4 \alpha_1 \alpha_2 + \delta\frac{\bm{\alpha}^2}{\alpha_3^2},
\end{equation}
where $(c_1,c_2,c_3,c_4,\lambda,\delta)$ is a set of physical parameters. The
terms of the Hamiltonian~\eqref{eq1_1} have the following meaning.

1. \textit{Kinetic energy and gyroscopic forces.} By~\eqref{intro_M_omega},
$\frac{1}{4}(M_1^2+M_2^2)+\frac{1}{2}(M_3-\lambda)^2=\omega_1^2+\omega_2^2+\frac{1}{2}\omega_3^2$
is the kinetic energy of the carrier with the moments of inertia $A=B=2$,
$C=1$. Expanding the square, we obtain
$\frac{1}{4}(M_1^2+M_2^2)+\frac{1}{2}M_3^2-\lambda M_3+\frac{1}{2}\lambda^2$;
the term $-\lambda M_3$, linear in the momenta, describes the gyroscopic
forces generated by the constant gyrostatic momentum (the rotor or the vortex
motion of the liquid in the cavities). For $\lambda=0$ we obtain an ordinary
rigid body.

2. \textit{Homogeneous field.} The potential $c_1\alpha_1+c_2\alpha_2$, linear
in $\alpha_i$, corresponds to a homogeneous force field, e.g., gravity: the
vector $(c_1,c_2,0)$ is proportional to the radius vector of the center of
mass, which lies in the equatorial plane of the ellipsoid of inertia
(Kovalevskaya condition). Since $A=B$, every axis in this plane is a principal
axis of inertia; therefore, the direction of the vector $(c_1,c_2,0)$ is
essential only with respect to the axes of the quadratic part of the potential
(see item~3).

3. \textit{Quadratic potential.} The potential
$c_3(\alpha_1^2-\alpha_2^2)+2c_4\alpha_1\alpha_2={\rm Re}\bigl[(c_3-{\rm i}\,c_4)(\alpha_1+{\rm i}\,\alpha_2)^2\bigr]$
is a harmonic (traceless) quadratic form in $\alpha_1,\alpha_2$. A potential
of this type appeared in the problem of the motion of a rigid body in an ideal
fluid (Kirchhoff equations) solved by S.\,A.\,Chaplygin~\cite{Chaplygin1903}.
Under a rotation of the body frame about the axis of symmetry by an angle
$\varphi$, the complex numbers $c_1-{\rm i}\,c_2$ and $c_3-{\rm i}\,c_4$ are
multiplied by ${\rm e}^{{\rm i}\varphi}$ and ${\rm e}^{2{\rm i}\varphi}$,
respectively. Hence one can always set $c_4=0$; the quantity
${\rm Im}\bigl[(c_1+{\rm i}\,c_2)^2(c_3-{\rm i}\,c_4)\bigr]=2c_1c_2c_3-(c_1^2-c_2^2)c_4$
is invariant, and it vanishes if and only if the vector $(c_1,c_2,0)$ is
directed along one of the axes of the quadratic potential (then
$c_2=c_4=0$ can be achieved simultaneously).

4. \textit{Singular potential.} On the leaf $\Gamma=a^2$ the term
$\delta\,\bm\alpha^2/\alpha_3^2=\delta a^2/\alpha_3^2$ is singular at
$\alpha_3=0$, i.e., when the axis of symmetry becomes horizontal; the
corresponding torque grows as $\alpha_3^{-3}$. For $\delta>0$ it is a
repulsive barrier which prevents the body from reaching the positions
$\alpha_3=0$ (the compact case), while for $\delta<0$ the energy is unbounded
from below in a neighborhood of these positions (the noncompact case). Such a
term was introduced by D.\,N.\,Goryachev~\cite{Goryachev1916}.

The generalization of the integrable Kovalevskaya\,--\,Chaplygin
case~\cite{Chaplygin1903} to a potential with a singularity was first carried
out by D.\,N.\,Goryachev in 1916~\cite{Goryachev1916}. The addition of a
constant gyrostatic momentum to the Kovalevskaya configuration was considered
in~\cite{Yehia1996}, where the additional integral for this configuration of
the body was also given. For $c_1=\gamma$, $c_3=c$, $c_2=c_4=0$ it reads, in
the variables $\boldsymbol\omega$, $\boldsymbol\alpha$,
\begin{equation}\label{eq1_4a}
    \begin{array}{l}
        F = \ds \left[ \omega_1^2 - \omega_2^2 - \gamma\alpha_1 + c \alpha_3^2 + \frac{\delta \left(\alpha_2^2 - \alpha_1^2\right)}{\alpha_3^2} \right]^2
            + \left( 2 \omega_1 \omega_2 - \gamma\alpha_2 - \frac{2 \delta\alpha_1 \alpha_2}{\alpha_3^2} \right)^2 \\[4mm]
        \ds \quad + 2 \lambda \left( \omega_3 - \lambda \right)
            \left[ \omega_1^2 + \omega_2^2 + \delta \left( 1 + \frac{{\boldsymbol\alpha}^2}{\alpha_3^2} \right) \right]
            - 4\lambda \alpha_3 \left[ \omega_1 (c\alpha_1 + \gamma) - c \alpha_2 \omega_2 \right].
    \end{array}
\end{equation}
The condition $\ell=0$ ensures integrability in quadratures, since
$\{F,H\}=0$ holds on this level. The history of the additional
integral~\eqref{eq1_4a} is briefly outlined in~\cite{Yehia2002}.

In the natural variables $\bm M$, $\bm\alpha$ the additional integral of the
whole six-parameter family can be represented in the form
\begin{equation}\label{eq1_4}
\begin{array}{l}
\ds F = \left[\frac{1}{4}(M_1^2 - M_2^2) - c_1 \alpha_1 + c_2 \alpha_2 + c_3 \alpha_3^2 - \delta\frac{\alpha_1^2 - \alpha_2^2}{\alpha_3^2} \right]^2\\[4mm]
\ds\quad + \left[\frac{1}{2} M_1 M_2 - c_1 \alpha_2 - c_2 \alpha_1 + c_4 \alpha_3^2 - 2\delta\frac{\alpha_1 \alpha_2}{\alpha_3^2} \right]^2
 + 2\lambda (M_3 - 2\lambda) \left[ \frac{1}{4}(M_1^2 + M_2^2) + \left(1 + \frac{\bm{\alpha}^2}{\alpha_3^2}\right)\delta \right]\\[4mm]
\ds\quad - 2\lambda \alpha_3 \bigl[ (c_1 + c_3 \alpha_1 + c_4 \alpha_2) M_1 + (c_2 - c_3 \alpha_2 + c_4 \alpha_1) M_2 \bigr].
\end{array}
\end{equation}
In a different form, the integral~\eqref{eq1_4} is given
in~\cite{Tsig2002,Tsig2003}:
\begin{equation}\label{eq1_5}
\begin{array}{l}
\ds K = \Bigl[ \frac{1}{4}(M_1^2 + M_2^2) +\lambda (M_3 - \lambda) + c_1 \alpha_1 + c_2 \alpha_2 + \delta \frac{\bm{\alpha}^2}{\alpha_3^2}\Bigr]^2 \\[4mm]
\ds\quad + 2 c_3 \Bigl[ \frac{1}{2}(M_1 - M_2)\alpha_3 - \lambda (\alpha_1 - \alpha_2) \Bigr] \Bigl[ \frac{1}{2}(M_1 + M_2)\alpha_3 - \lambda (\alpha_1 + \alpha_2) \Bigr]\\[4mm]
\ds\quad + (M_3 - 2\lambda) \bigl[ c_1 (M_1 \alpha_3 - 2 \lambda \alpha_1) + c_2 (M_2 \alpha_3 - 2 \lambda \alpha_2) \bigr]
 + c_4 (M_1 \alpha_3 - 2 \lambda \alpha_1) (M_2 \alpha_3 - 2 \lambda \alpha_2)\\[4mm]
\ds\quad - 2 c_1 c_2 \alpha_1 \alpha_2 - \frac{1}{2}(c_1^2 - c_2^2)(\alpha_1^2 - \alpha_2^2)
 - \frac{1}{2} (c_1^2 + c_2^2)\alpha_3^2 \\[4mm]
\ds\quad + 2\bigl[ c_3 (c_2 \alpha_2-c_1\alpha_1) - c_4 (c_1 \alpha_2 + c_2\alpha_1) \bigr]\alpha_3^2 + (c_3^2 + c_4^2)\alpha_3^4 .
\end{array}
\end{equation}
The integrals \eqref{eq1_4} and \eqref{eq1_5} not only commute on the level
${\mathcal P}^4=\{\Gamma=a^2,\ L=0\}$, i.e., are in involution, $\{F,K\}=0$,
with respect to the bracket~\eqref{intro_bracket_M}, but are also functionally
dependent on ${\mathcal P}^4$:
\begin{equation}\label{eq1_6}
K = F + (\delta + \lambda^2) (2H + \lambda^2) - (\delta - \lambda^2)^2 - \frac{1}{2}(c_1^2 + c_2^2)\bm{\alpha}^2.
\end{equation}

The integral~\eqref{eq1_5} is naturally associated with an algebraic curve
$\mathcal{E}(z, \zeta)=0$ whose coefficients are functions of $H$, $K$ and
$\boldsymbol{\alpha}^2$. This curve plays a key role in the Lax representation
of system~\eqref{eq1_01}. The Lax representation for the six-parameter
integrable Kovalevskaya\,--\,Chaplygin\,--\,Goryachev\,--\,Yehia family and
the spectral curve itself were obtained in~\cite{Tsig2002} (see
also~\cite{Tsig2003}). Moreover, the problem of constructing separation
variables for arbitrary values of the parameters
$(c_1,c_2,c_3,c_4,\lambda,\delta)$ was considered
in~\cite{Tsig2002,Tsig2003}. The spectral curve is given by the equation
\begin{equation}\label{eq1_7}
 \mathcal{E}(z, \zeta)=0, \qquad \mathcal{E}(z,\zeta)=\zeta^2+d_1\zeta+d_0.
\end{equation}
Taking~\eqref{eq1_6} into account, the coefficients $d_1$ and $d_0$ of the
spectral curve on the level of the first integrals $F=f$, $H=h$ take the form
\begin{equation*}
\begin{array}{l}
\ds d_1 = z^6 - 4 z^4 (2h + \lambda^2)\\[2mm]
\ds\quad + 16 z^2 \Bigl[f + (\delta + \lambda^2)(2h + \lambda^2) - (\delta - \lambda^2)^2 - \frac{1}{2}(c_1^2 + c_2^2)a^2\Bigr]
 + 32 a^2 (c_1^2 + c_2^2)(\delta - \lambda^2),\\[4mm]
\ds d_0 = 16 \Bigl[(c_1^2 + c_2^2)^2 + 2\bigl[(c_1^2 - c_2^2)c_3 + 2c_1c_2c_4\bigr]z^2 + (c_3^2 + c_4^2)z^4\Bigr]\\[2mm]
\ds\quad \times\bigl[(z - 2\lambda)^2 - 4\delta\bigr]\bigl[(z + 2\lambda)^2 - 4\delta\bigr]a^4.
\end{array}
\end{equation*}
Here $z$ is the spectral parameter and $\zeta$ is an eigenvalue of the Lax
matrix of the system~\cite{Tsig2002,Tsig2003}.

The aim of this paper is to construct an explicit parametrization of the
discriminant surface of this curve (i.e., of the set of values of the first
integrals for which the curve degenerates) and to show that critical
subsystems with one degree of freedom, integrable in elliptic quadratures,
arise on each of its sheets. Such a description makes it possible to treat in
a unified way all the particular cases known in the literature: the cases of
Kovalevskaya~\cite{Kowalevski1889}, Kovalevskaya\,--\,Yehia~\cite{Yehia1986},
Goryachev\,--\,Chaplygin~\cite{Chaplygin1903,Goryachev1916},
Kovalevskaya\,--\,Chaplygin, and their combinations with a gyrostatic
momentum and a singular potential~\cite{Yehia1996,Yehia1987}.

Some types of bifurcation diagrams for particular cases of the
Kovalevskaya\,--\,Chaplygin\,--\,Goryachev\,--\,Yehia family, namely, for the
Chaplygin problem of motion of a rigid body in a fluid (Kirchhoff equations
with an additional integral of degree four) and its generalizations, were
presented
in~\cite{RyabovOrel1998,Ryabov1999,Ryabov2000,RyabovOrel2001,Nikolaenko2014}.
However, the critical subsystems whose images under the momentum map form
the bifurcation curves were not integrated explicitly there. In the present paper, a number of such critical subsystems are singled
out by means of invariant relations, and their solutions are reduced to
elliptic quadratures.

We emphasize that the bifurcation diagram itself is not computed in full
generality in this paper. Our aim is to extract invariant critical subsystems
from the discriminant set: for a component of the discriminant set we
indicate invariant relations whose common level consists of critical points
of the momentum map and whose image is this component (or a part of it). We
do not claim that the subsystems found exhaust all critical points lying over
the corresponding components; the complete description of the critical set
and of the bifurcation diagrams for arbitrary values of the parameters is a
separate problem.

\section{Main Result}

The curve~\eqref{eq1_7} can be regarded as the zero level of the map
$\mathcal{E}:\overline{\mathbb{C}}\times\overline{\mathbb{C}}\to\overline{\mathbb{C}}$.
The discriminant surface $\widetilde{\Sigma}$ is defined as the set of values
of the integral constants $f$, $h$ and the parameters
$(c_1,c_2,c_3,c_4,\lambda,\delta)$ for which the system of equations
\begin{equation}\label{eq1_8}
{\mathcal E}(z,\zeta)=0,\qquad \frac{\partial}{\partial z}{\mathcal E}(z,\zeta)=0,\qquad
\frac{\partial}{\partial \zeta}{\mathcal E}(z,\zeta)=0
\end{equation}
has a solution in $\overline{\mathbb{C}}\times\overline{\mathbb{C}}$, i.e.,
when $0$ is a critical value of the map $\mathcal{E}$.

Condition~\eqref{eq1_8}, in turn, is equivalent to the compatibility of the
pair of equations
\begin{equation}\label{eq1_9}
\mathcal{D}(z)=\mathcal{D}^\prime(z)=0
\end{equation}
with respect to $z$, where $\mathcal{D}(z)=d_1^2-4d_0$ is the discriminant of
the quadratic (in $\zeta$) equation~\eqref{eq1_7} and the prime denotes the
derivative with respect to~$z$.

The discriminant $\mathcal{D}(z)$ can be represented as
\begin{equation}\label{eq1_10}
\mathcal{D}(z)=1024\, z^2\, {\mathcal R}(s),\qquad z^2=-4s,
\end{equation}
where the polynomial ${\mathcal R}(s)$ has the explicit form
\begin{equation*}
\begin{aligned}
{\mathcal R}(s) &= a^{2} (c_{1}^{2} + c_{2}^{2}) (s + \delta - \lambda^{2}) \bigl[ f + (2h + s - \delta)(s + \delta) + (2h + s + 3\delta)\lambda^{2} \bigr] \\
&\quad - s \bigl[ f + (2h + s - \delta)(s + \delta) + (2h + s + 3\delta)\lambda^{2} \bigr]^{2}+ a^{4} \Bigl\{ (c_{1}^{2} + c_{2}^{2})^{2} \lambda^{2} \\
&\quad - 2 \bigl[ (c_{1}^{2} - c_{2}^{2}) c_{3} + 2 c_{1} c_{2} c_{4} - 2 (c_{3}^{2} + c_{4}^{2}) s \bigr] \bigl[ (s + \delta)^{2} + 2(s - \delta)\lambda^{2} + \lambda^{4} \bigr] \Bigr\}.
\end{aligned}
\end{equation*}

By~\eqref{eq1_10}, the point $z_0=0$ always satisfies~\eqref{eq1_9} (being a
branch point of multiplicity~2); therefore, the nontrivial singular points
with $z_0\ne 0$ are of main interest. Their existence is equivalent to the
existence of a multiple root of the polynomial ${\mathcal R}(s)$:
\begin{equation}\label{eq1_11}
{\mathcal R}(s)={\mathcal R}^\prime(s)=0.
\end{equation}

To obtain an explicit parametrization of the discriminant surface
$\widetilde{\Sigma}$, we transform the first equation of
system~\eqref{eq1_11} to the form
\begin{equation}\label{eq1_12}
w^2 = a^4 P Q,
\end{equation}
introducing the auxiliary quantities
\begin{equation}\label{eq1_13}
\begin{array}{c}
P = u^2+v^2,\qquad
Q = (s+\delta)^2 + 2(s-\delta)\lambda^2 + \lambda^4,\\[2mm]
u = c_1^2-c_2^2-4 c_3 s,\qquad
v = 2 (c_1c_2-2c_4 s)
\end{array}
\end{equation}
and the quantity $w$, which is expressed in terms of the constants $f$, $h$ of
the first integrals and the variable $s$ as
\begin{equation}\label{eq1_14}
w = a^2 (c_1^2 + c_2^2)(s + \delta - \lambda^2) - 2s \bigl[ f + s^2 - \delta^2 + (s + 3\delta)\lambda^2 + 2h(s + \delta + \lambda^2) \bigr].
\end{equation}
Indeed, a direct computation gives the identity
\begin{equation*}
-4s\,{\mathcal R}(s)=w^2-a^4PQ .
\end{equation*}
Thus, for fixed $(c_1,c_2,c_3,c_4,\lambda,\delta)$ and $a\neq0$, the
equation~\eqref{eq1_12} defines an elliptic curve in the plane $(s,w)$ provided
that the polynomial $PQ$ (in general, of degree four in $s$) has no multiple roots. The main
result of the paper is the following theorem.

\begin{teo}\label{thmSigma}
Let $a\neq0$ and let the curve~\eqref{eq1_12} be nonsingular, i.e., the
polynomial $PQ$ has no multiple roots \emph{(}the exceptional
cases~\eqref{eq1_16},~\eqref{eq1_17} below are excluded\emph{)}. Then the
part of the discriminant surface $\widetilde{\Sigma}$ corresponding to the
singular points of the curve~\eqref{eq1_7} with $z_0\neq0$ is the image of the
points $(s,w)$ of the curve~\eqref{eq1_12} with $s\neq0$ under the map
\begin{equation}\label{eq1_15}
  \widetilde{\Sigma}:\left\{\begin{array}{l}
  \ds f = Q + a^2\frac{\left(c_1^2+c_2^2\right) \left[(s+\delta)^2 - 2s\lambda^2 - \lambda^4\right]}{2 s^2}\\[5mm]
   \ds\qquad +\frac{a^4\Bigl(4s(u^2+v^2)\delta\lambda^2 - \left[(c_1^2-c_2^2)u + 2c_1c_2 v\right](s+\delta+\lambda^2)Q\Bigr)}{2 s^2 w},\\[6mm]
\ds h = -s - \frac{\lambda^2}{2} + \frac{a^2\left(c_1^2+c_2^2\right)\left(\lambda^2-\delta\right)}{4 s^2}\\[5mm]
   \ds\qquad +\frac{a^4 \Bigl(\left[(c_1^2-c_2^2)u + 2c_1c_2 v\right]Q - s(u^2+v^2)(s+\delta+\lambda^2)\Bigr)}{4 s^2 w}.
  \end{array}\right.
\end{equation}
where $u$, $v$, $P$, $Q$ are given by~\eqref{eq1_13}. At every such point
$w\neq0$, and the value of $w$ coincides with the value of the
expression~\eqref{eq1_14} at the point $(f,h)$ given by~\eqref{eq1_15}.
\end{teo}

\begin{proofn}
Since $z_0^2=-4s$, the singular points with $z_0\neq0$ correspond to $s\neq0$.
Differentiating the identity $-4s\,{\mathcal R}(s)=w^2-a^4PQ$ with respect to
$s$ at fixed $f$, $h$, we obtain
$-4{\mathcal R}-4s{\mathcal R}^\prime=2w\,w_s-a^4(PQ)^\prime$, where
$w_s=\partial w/\partial s$. Hence, for $s\neq0$, system~\eqref{eq1_11} is
equivalent to the system
\begin{equation*}
w^2=a^4PQ,\qquad 2w\,w_s=a^4(PQ)^\prime .
\end{equation*}
If $w=0$, then $PQ=(PQ)^\prime=0$ at the point $s$, i.e., $s$ is a multiple
root of $PQ$, which contradicts the nonsingularity of the curve; hence
$w\neq0$. By~\eqref{eq1_14}, the quantities $w$ and $w_s$ are linear in $f$
and $h$:
\begin{equation*}
\begin{array}{l}
w=a^2(c_1^2+c_2^2)(s+\delta-\lambda^2)-2sB,\qquad
w_s=a^2(c_1^2+c_2^2)-2B-2s\,(2s+\lambda^2+2h),\\[2mm]
B=f+s^2-\delta^2+(s+3\delta)\lambda^2+2h(s+\delta+\lambda^2),
\end{array}
\end{equation*}
and the Jacobian of this linear map equals
\begin{equation*}
\frac{\partial(w,w_s)}{\partial(f,h)}=
\left|\begin{array}{cc}-2s & -4s(s+\delta+\lambda^2)\\ -2 & -4(2s+\delta+\lambda^2)\end{array}\right|=8s^2\neq0 .
\end{equation*}
Therefore, for every point $(s,w)$ of the curve~\eqref{eq1_12} with $s\neq0$,
the linear system
$w(f,h)=w$, $w_s(f,h)=a^4(PQ)^\prime/(2w)$
has a unique solution $(f,h)$. Solving it and simplifying the result by
means of the relation $w^2=a^4PQ$, we arrive at~\eqref{eq1_15}. Conversely,
for $(f,h)$ given by~\eqref{eq1_15} both equations of the above system hold,
and hence ${\mathcal R}(s)={\mathcal R}^\prime(s)=0$.
\end{proofn}

Thus the discriminant surface is parametrized by the points of the elliptic
curve~\eqref{eq1_12}: to each value of $s\neq0$ there correspond two points of
$\widetilde{\Sigma}$, which differ in the sign of
$w=\pm a^2\sqrt{PQ}$. The exceptional case where $P$ or $Q$ has multiple roots
arises in one of the two situations:
\begin{equation}\label{eq1_16}
\mathcal{D}_1:\quad (c_1^2-c_2^2)c_4 = 2 c_1 c_2 c_3,
\end{equation}
or
\begin{equation}\label{eq1_17}
\mathcal{D}_2:\quad \delta\lambda = 0.
\end{equation}
Conditions~\eqref{eq1_16} and~\eqref{eq1_17} may also hold simultaneously.

As a rule, the discriminant surface of the algebraic curve corresponding to
the Lax representation contains the bifurcation diagram of the integral map.
The explicit parametrization~\eqref{eq1_15} of this surface makes it possible
to study in detail the phase topology of the whole integrable
Kovalevskaya\,--\,Chaplygin\,--\,Goryachev\,--\,Yehia family. In particular, it
can be used to analyze bifurcations of Liouville tori in the compact case and
of cylinders in the noncompact case (see~\cite{BF,BolBorMam1} for the general
theory).

\section{The Kovalevskaya Case at Zero Area Constant}

\begin{figure}[!ht]
  \centering
  \figplace{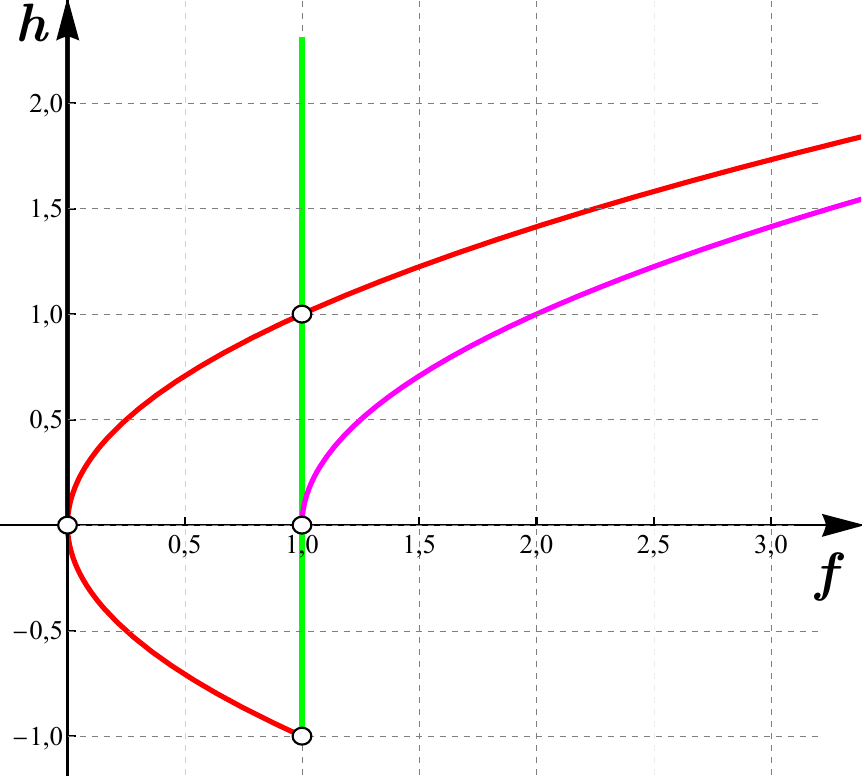}{width=0.6\textwidth}
  \caption{Bifurcation diagram of the integrable Kovalevskaya case at zero area constant.}
  \label{figKowa}
\end{figure}

Let the parameters satisfy the conditions
\begin{equation}\label{eq2_1}
c_1=-1,\qquad c_2=c_3=c_4=\lambda=\delta=0,\qquad a=1.
\end{equation}
The angular momentum vector $\boldsymbol M$ and the angular velocity vector
${\boldsymbol\omega}=\partial H/\partial{\boldsymbol M}$ are related by
\begin{equation}\label{eq2_2}
  M_1=2\omega_1,\qquad M_2=2\omega_2,\qquad M_3=\omega_3.
\end{equation}
Under these conditions the Hamiltonian takes the form
\begin{equation}\label{eq2_3}
  H_{\rm class}=\omega_1^2+\omega_2^2+\frac{1}{2}\omega_3^2-\alpha_1.
\end{equation}
The area integral reads
\begin{equation}\label{eq2_3a}
  L_{\rm class}=\frac{1}{2}\,{\boldsymbol M}\cdot{\boldsymbol\alpha}=\omega_1\alpha_1+\omega_2\alpha_2+\frac{1}{2}\omega_3\alpha_3,
\end{equation}
and its constant is assumed to be zero, $\ell=0$. Recall the famous
Kovalevskaya integral
\begin{equation}\label{eq2_3b}
  F_{\rm class}=(\omega_1^2-\omega_2^2+\alpha_1)^2+(2\omega_1\omega_2+\alpha_2)^2.
\end{equation}
System~\eqref{eq1_11} is equivalent to
\begin{equation}\label{eq2_4}
{\mathcal R}(s,f,h)={\mathcal R}^\prime(s,f,h)=0,
\end{equation}
where
\begin{equation}\label{eq2_5}
  \mathcal{R}(s,f,h)=-s(s^2+2h s+f)(s^2+2h s+f-1).
\end{equation}
System~\eqref{eq2_4} is compatible if
\begin{equation}\label{eq2_6}
  f=0,\qquad f=1,\qquad f=h^2,\qquad f=h^2+1.
\end{equation}
The discriminant set~\eqref{eq2_6} of the polynomial~\eqref{eq2_5} contains
the bifurcation diagram of the integrable Kovalevskaya case at zero area
constant (Fig.~\ref{figKowa}).

It is interesting to note that the polynomial obtained by Kovalevskaya
herself~\cite{Kowalevski1889} (see also the paper by
K\"otter~\cite{Kotter1893}) at zero area constant has the form
\begin{equation}\label{eq2_7}
{\mathcal R}_{\rm class}=s\bigl[(s-h)^2-f\bigr](s^2-2hs+h^2+1-f).
\end{equation}
In both cases we still deal with polynomials of degree five (at zero area
constant), which leads to hyperelliptic quadratures.

The critical sets of the momentum map of the Kovalevskaya top carry the
especially remarkable (simplest) motions classified by
G.\,G.\,Appelrot~\cite{Appelrot1940}; their explicit solutions in finite form
are collected in the monograph of A.\,I.\,Dokshevich~\cite{Dokshevich1992}. In
the space of the constants of the first integrals, the Appelrot classes
correspond to the plane $f=0$ (class~I, or the Delone class), the surface
$f=(h-2g^2)^2$ (classes~II and~III) and the surface of multiple roots of the
cubic factor of the Kovalevskaya polynomial (class~IV), where $g$ is the
constant of the area integral in the normalization
of~\cite{KharlamovMP1988}. At zero area constant the first two of them give
the curves $f=0$ and $f=h^2$ of the set~\eqref{eq2_6}, while the surface of
class~IV, given parametrically by $h=\sigma+g^2/\sigma^2$,
$f=1-2g^2/\sigma+g^4/\sigma^4$~\cite{KharlamovMP1988}, tends as $g\to 0$ to
the pair of curves $f=1$ and $f=h^2+1$, $h>0$ (the latter is obtained for
$\sigma=g\tau$, $h\to 1/\tau^2$). Thus, all the curves~\eqref{eq2_6} are the
images of the Appelrot classes.

\section{The Kovalevskaya\,--\,Yehia Case at Zero Area Constant}

Consider the particular case corresponding to the classical Kovalevskaya
problem with a gyrostatic term (the Kovalevskaya\,--\,Yehia case) at zero
area constant ($\ell=0$). This case generalizes the classical Kovalevskaya
problem to the presence of a gyrostatic momentum ($\lambda \neq 0$) and
corresponds to the motion of a heavy rigid body with a fixed point under the
condition $A=B=2C$. Integrability is preserved for a nonzero constant
gyrostatic momentum directed along the axis of dynamical symmetry.

We choose the following values of the parameters:
\begin{equation}\label{eq3_1}
  c_1=-1,\qquad c_2=c_3=c_4=\delta=0,\qquad a=1,\qquad \lambda\neq 0.
\end{equation}
The angular momentum vector $\boldsymbol M$ and the angular velocity vector
${\boldsymbol\omega}=\partial H/\partial{\boldsymbol M}$ are related by
\begin{equation}\label{eq3_2}
  M_1=2\omega_1, \qquad M_2=2\omega_2, \qquad M_3=\omega_3+\lambda.
\end{equation}
Under these conditions the first integrals have the form
\begin{align}
    &H=\omega _1^2+\omega _2^2+\frac{1}{2}\omega _3^2-\alpha_1=h \quad\text{(Hamiltonian)}, \notag \\
    &L=\frac{1}{2}\,{\boldsymbol M\cdot\boldsymbol\alpha}=\omega_1\alpha_1+\omega_2\alpha_2+\frac{1}{2}(\omega_3+\lambda)\alpha_3=\ell=0 \quad\text{(area integral)}, \notag \\[2mm]
    &F_{Y}=\left(\omega_1^2-\omega_2^2+\alpha_1\right)^2+
           \left(2\omega_1\omega_2+\alpha_2\right)^2
     +2\lambda(\omega_3-\lambda)(\omega_1^2+\omega_2^2)+4\lambda\omega_1\alpha_3=f, \label{eq3_3}\\[2mm]
    &\Gamma=\boldsymbol\alpha^2=\alpha_1^2+\alpha_2^2+\alpha_3^2=1 \quad\text{(geometric integral)}. \notag
\end{align}
The integral~\eqref{eq3_3} is in fact general (it exists also for
$\ell\neq 0$) and was first found in~\cite{Yehia1986}. The bifurcation
diagram and the bifurcations of the first integrals, in particular, at zero
area constant ($\ell=0$), were presented in~\cite{KharlRyabov1997}.

\begin{figure}[!ht]
  \centering
  \begin{minipage}[t]{0.33\textwidth}\centering\figplace{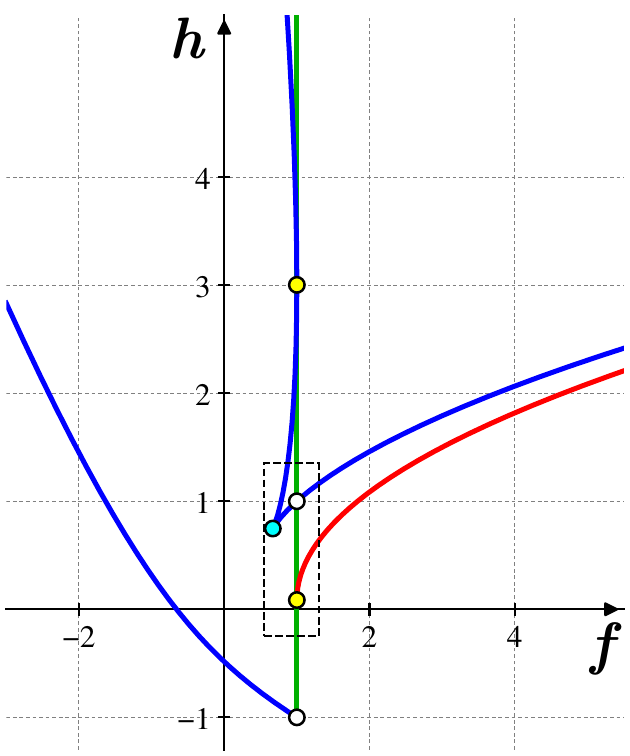}{width=\linewidth}\\(a)\end{minipage}\hfill
  \begin{minipage}[t]{0.33\textwidth}\centering\figplace{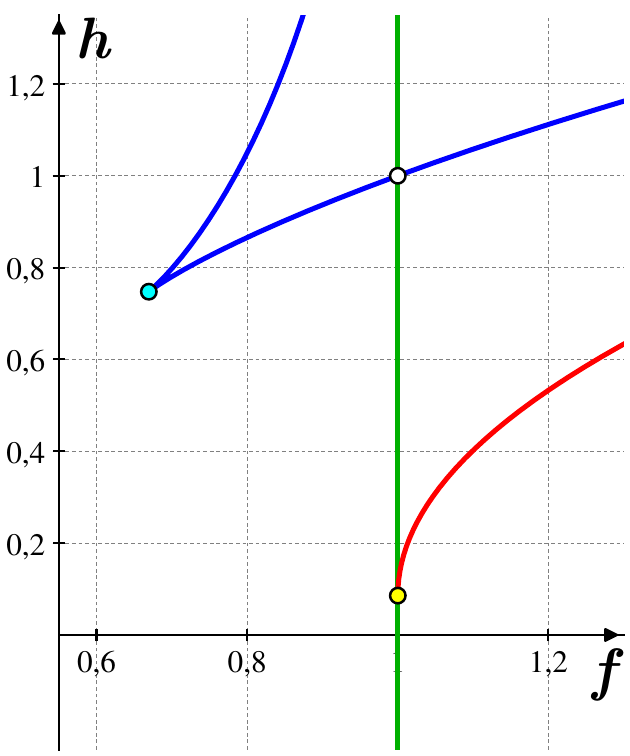}{width=\linewidth}\\(b)\end{minipage}\hfill
  \begin{minipage}[t]{0.33\textwidth}\centering\figplace{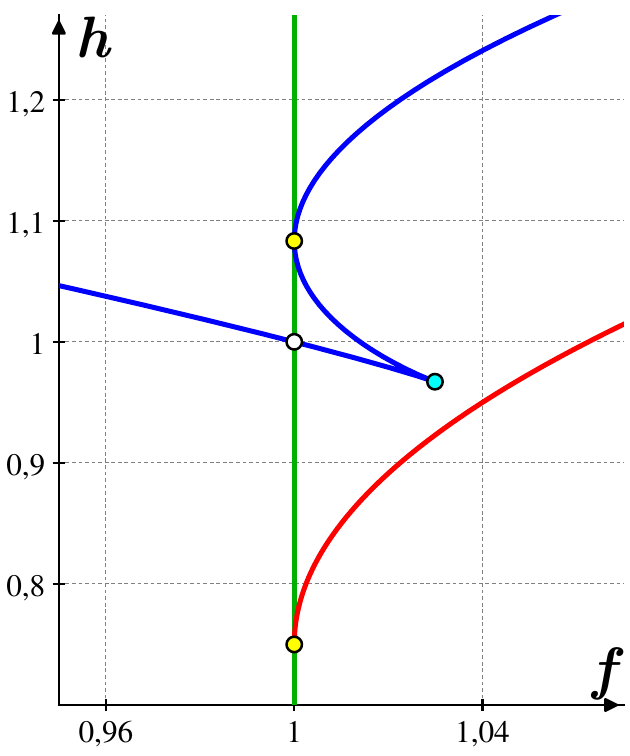}{width=\linewidth}\\(c)\end{minipage}
  \caption{Bifurcation diagram of the integrable Kovalevskaya\,--\,Yehia case at zero area
  constant: (a) $\lambda=0.414$ ($0<\lambda^2<1$); (b) its enlarged fragment (the dashed
  rectangle in (a)); (c) the enlarged fragment in the neighbourhood of the point $(1,1)$ for
  $\lambda^2=1.5$ ($1<\lambda^2<8/(3\sqrt{3})$). Curves: $f=1$, $h\ge-1$ (green), $f=1+(h-\lambda^2/2)^2$, $h\ge\lambda^2/2$ (red), and the
  parametric curve~\eqref{eq3_6} for $0<s\le 1$ and $s<0$ (blue). Yellow points are the points
  of tangency, the cyan point is the cusp~\eqref{eq3_8}, and white points are the points of
  intersection.}
  \label{figKY}
\end{figure}

However, an explicit real algebraic separation of variables and the
Abel\,--\,Jacobi equations have not been found so far even for $\ell=0$.
Below we present a polynomial which is presumably responsible for such a
separation. To find it, we turn to system~\eqref{eq1_11} with the
parameters~\eqref{eq3_1}:
\begin{equation}\label{eq3_4}
{\mathcal R}(s,f,h,\lambda)={\mathcal R}^\prime(s,f,h,\lambda)=0,
\end{equation}
where the polynomial ${\mathcal R}(s,f,h,\lambda)$, which is of degree five in
$s$, has the explicit form
\begin{equation}\label{eq3_5}
  {\mathcal R}(s,f,h,\lambda)=\bigl[(s + 2 h) (s + \lambda^2) + f - 1\bigr] \Bigl\{s \bigl[(s + 2 h) (s + \lambda^2) + f\bigr] + \lambda^2\Bigr\}.
\end{equation}
The discriminant set is determined by the compatibility conditions of
system~\eqref{eq3_4}, which are written as
\begin{equation}\label{eq3_6}
  f=1,\qquad
  f=1+\Bigl(h-\frac{\lambda^2}{2}\Bigr)^2,\qquad
  \left\{\begin{array}{l}
   \ds f=(s+\lambda^2)^2-\frac{\lambda^2(\lambda^2+2s)}{s^2},\\[4mm]
  \ds h=-\frac{\lambda^2}{2}-s+\frac{\lambda^2}{2s^2}.
  \end{array}\right.
\end{equation}
The set~\eqref{eq3_6} contains the bifurcation diagram of the integrable
Kovalevskaya\,--\,Yehia case at zero area constant
($\ell=0$)~\cite{KharlRyabov1997} (Fig.~\ref{figKY}). The key observation is that the spectral
parameter $s$ of the corresponding algebraic curve coincides with the value
of the partial integral $S$ in one of the critical subsystems. This clarifies
the role of this parameter.

The set~\eqref{eq3_6} is a deformation of the set~\eqref{eq2_6}. Indeed, as
$\lambda\to 0$ the curves $f=1$ and $f=1+(h-\lambda^2/2)^2$ pass into the
curves $f=1$ and $f=h^2+1$ of class~IV, whereas the parametric curve
in~\eqref{eq3_6} tends to the curve $f=h^2$ (for bounded $s\neq 0$) and to the
ray $f=0$, $h>0$ (for $s=\lambda\varsigma\to 0$, where $h\to 1/(2\varsigma^2)$).
Therefore, the curves~\eqref{eq3_6} correspond to the generalizations of the
Appelrot classes to the Kovalevskaya gyrostat: the parametric component
generalizes classes~I--III, and the two other curves generalize class~IV.
Particular solutions of the equations of motion of the Kovalevskaya gyrostat
generalizing the Appelrot classes were found by E.\,I.\,Kharlamova and
P.\,V.\,Kharlamov~\cite{KharlamovaKharlamov1969} and by
P.\,V.\,Kharlamov~\cite{KharlamovPV1971}. The complete description of the
critical set and of the bifurcations of the first integrals at zero area
constant is given in~\cite{KharlRyabov1997}, and the extensions of the
Appelrot classes to the generalized gyrostat in a double force field are
obtained in~\cite{KharlamovRCD2014}.

The special points of the bifurcation diagram are easily found from the
parametrization~\eqref{eq3_6}. Since
\begin{equation}\label{eq3_7}
  f-1=\frac{(s+\lambda^2)^2(s^2-1)}{s^2},\qquad
  \frac{df}{ds}=-2(s+\lambda^2)\frac{dh}{ds},\qquad
  \frac{dh}{ds}=-1-\frac{\lambda^2}{s^3},
\end{equation}
the parametric curve meets the line $f=1$ at the points $(1,-1)$ ($s=1$) and
$(1,1)$ ($s=-1$) and touches it at the point
$\bigl(1,\ (\lambda^2+\lambda^{-2})/2\bigr)$ ($s=-\lambda^2$); the curve
$f=1+(h-\lambda^2/2)^2$ touches the line $f=1$ at the point $(1,\lambda^2/2)$.
The parametric curve has the cusp at $s=-\lambda^{2/3}$:
\begin{equation}\label{eq3_8}
  f=\lambda^{4/3}\bigl(\lambda^{8/3}-3\lambda^{4/3}+3\bigr),\qquad
  h=\frac{1}{2}\,\lambda^{2/3}\bigl(3-\lambda^{4/3}\bigr).
\end{equation}

\section{The Goryachev\,--\,Chaplygin Case}

In~\cite{Goryachev1916} an integrable case was found in which the Hamiltonian
has the form
\begin{equation}\label{eq4_1}
  H=\frac{1}{2}(M_1^2+M_2^2)+M_3^2+\frac{1}{2}\left[c(\alpha_1^2-\alpha_2^2)+\frac{b}{\alpha_3^2}\right].
\end{equation}
For zero area constant, $\ell=0$, the system has the first integral
\begin{equation}\label{eq4_2}
F=\left[M_1^2-M_2^2+c\alpha_3^2-\frac{b(\alpha_1^2-\alpha_2^2)}{a^2\alpha_3^2}
\right]^2+4\left[M_1 M_2-\frac{b\alpha_1\alpha_2}{a^2\alpha_3^2}\right]^2.
\end{equation}
Since $F$ is a sum of squares, we denote its value by $f^2$, $f\geqslant 0$. In the
particular case $b=0$ this integral was found by S.\,A.\,Chaplygin
in~\cite{Chaplygin1903}, where the problem for $b=0$ was also reduced to
elliptic quadratures. In~\cite{Tsiganov2010} a choice of separation variables
was proposed on the basis of the bi-Hamiltonian approach. A real algebraic
separation of variables was carried out in~\cite{Ryabov2011}.

The phase topology of the Goryachev case with the parameters $a=1$, $c=1$,
$b>0$ was studied in~\cite{Ryabov2014} by means of the method of Boolean
functions developed by M.\,P.\,Kharlamov for algebraically separable systems.
In this case the solution reduces to hyperelliptic quadratures described by
the Abel\,--\,Jacobi equations involving the polynomial of degree six
\begin{equation}\label{eq4_3}
  W(u)=\frac{1}{b}\,(2b+k-u^2)(2b-k+u^2)\bigl[(u-b)^2-f^2\bigr],
\end{equation}
where $f^2$ is the constant of the integral~\eqref{eq4_2} and $k$ is the
constant of the additional integral
\begin{equation}\label{eq4_4}
  K=\left[M_1^2+M_2^2+\frac{b}{\alpha_3^2}\right]^2+2c\alpha_3^2(M_1^2-M_2^2)+c^2\alpha_3^4.
\end{equation}
The integral in the form~\eqref{eq4_4} was given in~\cite{Tsiganov2010}. On
the zero level of the area integral ($\ell=0$) it is expressed through the
Hamiltonian~\eqref{eq4_1} and the integral~\eqref{eq4_2} by the relation
\begin{equation}\label{eq4_5}
  K=F+\frac{4b}{a^2}\,H-\frac{b^2}{a^4}.
\end{equation}
For comparison with the discriminant of the polynomial~\eqref{eq4_3}, we turn
again to system~\eqref{eq1_11} with the obvious changes of the parameters and
of the constants of the first integrals
\begin{equation}\label{eq4_6}
  c_1=c_2=c_4=\lambda=0,\qquad \delta=\frac{b}{4},\qquad
  c_3=\frac{c}{4},\qquad f\to\frac{f^2}{16},\qquad h\to\frac{b^2+a^4(k-f^2)}{8a^2 b}.
\end{equation}
Setting further $a=1$, $c=1$, we arrive at the system
\begin{equation}\label{eq4_7}
{\mathcal R}(s,k,f,b)={\mathcal R}^\prime(s,k,f,b)=0,
\end{equation}
in which the polynomial $\mathcal{R}(s)$ of degree five is
\begin{equation}\label{eq4_8}
  \begin{aligned}
  \mathcal{R}(s,k,f,b)&=s\Bigl\{16 b s^2+4\bigl[k-f^2+b(b-2)\bigr]s+b (k-2 b)\Bigr\}\\
  &\quad\times\Bigl\{16 b s^2+4\bigl[k-f^2+b(b+2)\bigr]s+b (k+2 b)\Bigr\}.
  \end{aligned}
\end{equation}
The discriminant set of the polynomial~\eqref{eq4_8} coincides with that of
the polynomial~\eqref{eq4_3}:
 \begin{equation}\label{eq4_9}
   k=\pm 2b,\qquad f=0,\qquad k=\pm 2b+(f\pm b)^2.
 \end{equation}

\begin{figure}[!ht]
  \centering
  \begin{minipage}[t]{0.48\textwidth}\centering\figplace{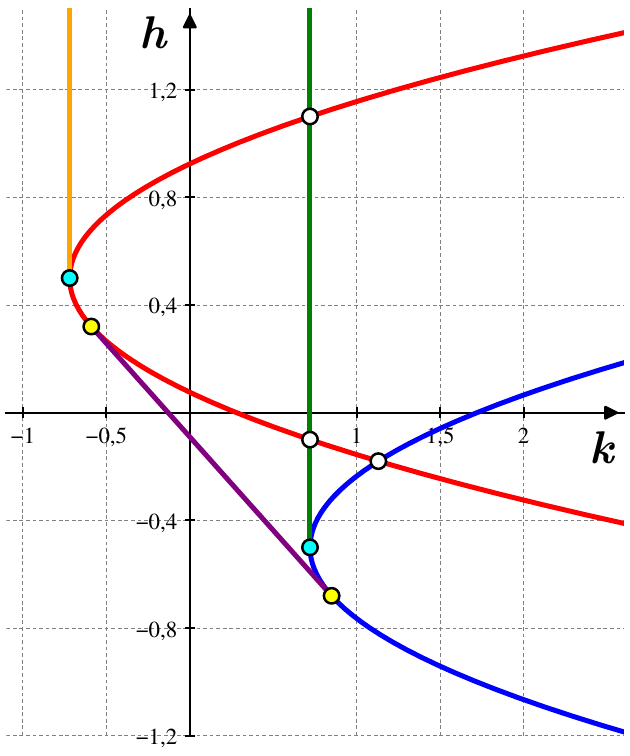}{width=\linewidth}\\(a)\end{minipage}\hfill
  \begin{minipage}[t]{0.48\textwidth}\centering\figplace{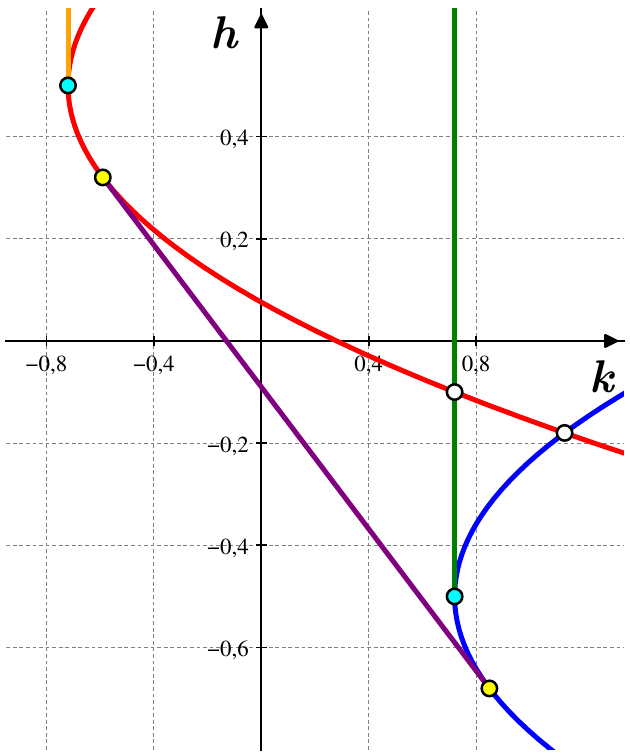}{width=\linewidth}\\(b)\end{minipage}
  \caption{The bifurcation diagram of the noncompact Goryachev case for
  $a=c=1$, $b=-0.36$ in the plane $(k,h)$ (a) and its enlarged fragment (b).
  Curves: $l$ (purple), $\pi_+$ (blue), $\pi_-$ (red), $l_-$ (green),
  $l_+$ (orange). Yellow points: $\bigl(b^2\mp2b,\frac{b\mp1}{2}\bigr)$, where
  $l$ touches $\pi_\pm$; cyan points: $\bigl(\mp2b,\mp\frac12\bigr)$, the
  vertices of $\pi_\pm$; white points: $\bigl(b^2+1,\frac b2\bigr)$ and
  $\bigl(-2b,\frac12\mp\sqrt{-b}\bigr)$.}
  \label{figGorNC}
\end{figure}

We also present the polynomial and its discriminant set in which $b$, $h$
and the constant $k$ of the additional integral play the role of parameters.
Using relation~\eqref{eq4_5}, we express the constant of the
integral~\eqref{eq4_2} through $h$ and $k$:
\begin{equation}\label{eq4_10}
f^2=k+\frac{b}{a^4}\,(b-4 a^2 h), \qquad a=1.
\end{equation}
The required polynomial has the form
\begin{equation}\label{eq4_11}
\mathcal{R}(s,h,k,b)=s \bigl[16 s^2 + 8 (2 h - 1) s + k - 2 b\bigr] \bigl[16 s^2 + 8 (2 h + 1) s + k + 2 b\bigr].
\end{equation}
The discriminant set containing the bifurcation diagram both for the compact
($b>0$) and for the noncompact ($b<0$) cases is given by the equations
\begin{equation}\label{eq4_12}
k=\pm 2b,\qquad k=4bh-b^2,\qquad k=(2h\pm 1)^2\mp 2b.
\end{equation}
For $-1<b<0$ (the noncompact case) the bifurcation diagram of the momentum
map was obtained in~\cite{Nikolaenko2017}. In the plane $(k,h)$ it consists of
the segment $l:\ k=4bh-b^2$, $\frac{b-1}{2}\leqslant h\leqslant\frac{b+1}{2}$,
which touches the parabolas
$\pi_\pm:\ k=(2h\pm1)^2\mp2b$ at its endpoints, of these parabolas, and of
the half-lines $l_\pm:\ k=\pm2b$, $h\geqslant\pm\frac12$, starting at the
vertices of the parabolas $\pi_\mp$; see Fig.~\ref{figGorNC}.

It would be interesting to find a relation between the roots of the
polynomials~\eqref{eq4_3} and \eqref{eq4_8}, \eqref{eq4_11}.

We mention the papers~\cite{Nikolaenko2016,Nikolaenko2017}, in which a
topological analysis of this integrable Chaplygin\,--\,Goryachev case of
rigid body dynamics was carried out on the basis of the Fomenko\,--\,Zieschang
theory. In particular, the invariants (marked molecules) were obtained which
give a complete description of the systems of Chaplygin\,--\,Goryachev type
on various energy levels from the point of view of Liouville classification.
Noncompact bifurcations of cylinders in this case were studied
in~\cite{Nikolaenko2017}.

\section{The Kovalevskaya\,--\,Chaplygin Case, I}

The classical Kovalevskaya\,--\,Chaplygin case describes the motion of a rigid
body in a force field with a potential containing linear and quadratic parts:
$$
V(\boldsymbol\alpha) = c_1\alpha_1 + c_2\alpha_2 + c_3(\alpha_1^2-\alpha_2^2) + 2c_4\alpha_1\alpha_2.
$$
The linear component $c_1\alpha_1 + c_2\alpha_2$ corresponds to a homogeneous
field (e.g., the gravity field); the vector $(c_1, c_2, 0)$ is proportional to
the radius vector of the center of mass. As noted in the Introduction, one can
always choose the body frame so that the quadratic part of the potential is
diagonal ($c_4=0$); the position of the center of mass is then characterized
by its angle with the axes of the quadratic potential.

First we consider the particular configuration where the center of mass lies
on one of the axes of the quadratic potential, which corresponds to the
conditions $c_2 = 0$, $c_4 = 0$ (the case $\mathcal{D}_1$ in~\eqref{eq1_16}).
Thus, we consider the following set of parameters:
\begin{equation}\label{eq5_1}
  c_1=\gamma,\qquad c_2=0,\qquad c_4=0,\qquad \delta=0,\qquad \lambda=0,\qquad c_3=c,\qquad a=1.
\end{equation}
For these values the Hamiltonian $H$ and the additional integral $F$ take the
form
\begin{equation}\label{eq5_2}
  \begin{array}{l}
  H=\dfrac{1}{4}(M_1^2+M_2^2)+\dfrac{1}{2}M_3^2+\gamma\alpha_1+c(\alpha_1^2-\alpha_2^2),\\[4mm]
  F=\left[\dfrac{1}{4}(M_1^2-M_2^2)-\gamma\alpha_1+c\alpha_3^2\right]^2+
  \left[\dfrac{1}{2}M_1M_2-\gamma\alpha_2\right]^2.
  \end{array}
\end{equation}

\begin{figure}[!ht]
  \centering
  \begin{minipage}[t]{0.5\textwidth}\centering\figplace{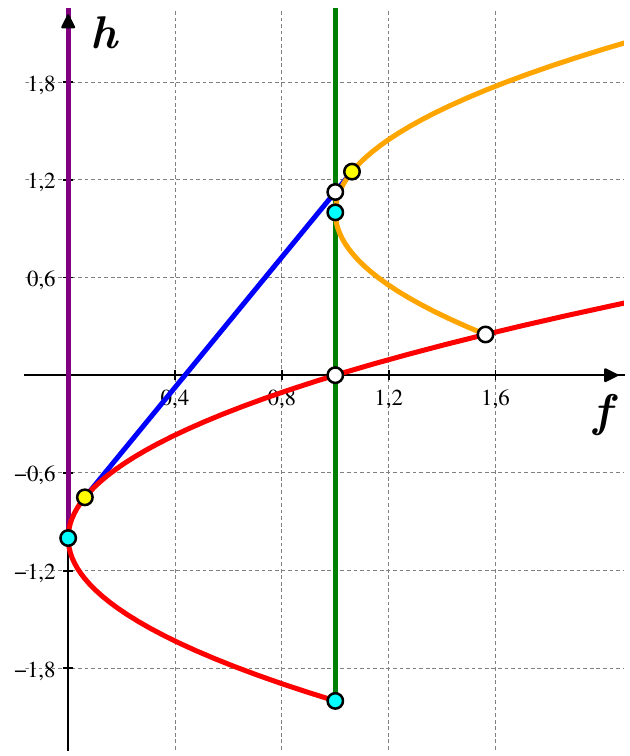}{width=\linewidth}\\(a)\end{minipage}\hfill
  \begin{minipage}[t]{0.5\textwidth}\centering\figplace{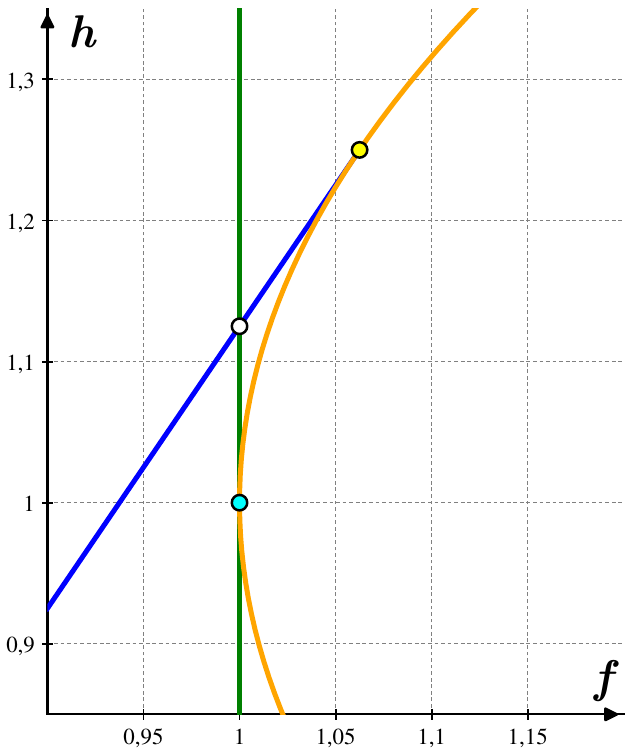}{width=\linewidth}\\(b)\end{minipage}
  \caption{The bifurcation diagram of the Kovalevskaya\,--\,Chaplygin case~I for
  $\gamma=1$, $c=-1$ (a) and its enlarged fragment in the neighbourhood of the
  point $(f,h)=(\gamma^2,-c)$ (b). Curves: $f=0$ (purple),
  $f=\frac{\gamma^2}{2}\bigl(1-\frac{\gamma^2}{8c^2}-\frac{h}{c}\bigr)$ (blue),
  $f=\gamma^2$ (green), $f=(h-c)^2$ (red), $f=(h+c)^2+\gamma^2$ (orange).
  Yellow points are the points of tangency, cyan points are the endpoints
  and vertices, white points are the points of intersection of the curves.}
  \label{figKChI}
\end{figure}

The polynomial~\eqref{eq1_11} determining the discriminant set
$\widetilde{\Sigma}$ is written as
\begin{equation}\label{eq5_3}
  \mathcal{R}(s,f,h,c,\gamma)=s\bigl[s^2+2(h-c)s+f\bigr]\bigl[s^2+2(h+c)s+f-\gamma^2\bigr],
\end{equation}
and the set $\widetilde{\Sigma}$ itself, which contains the bifurcation
diagram of the momentum map, is given by the equations
\begin{equation}\label{eq5_4}
  f=0,\qquad
  f=\frac{\gamma^2}{2}\left(1-\frac{\gamma^2}{8c^2}-\frac{h}{c}\right),\qquad
  f=\gamma^2,\qquad
  f=(h-c)^2,\qquad
  f=(h+c)^2+\gamma^2.
\end{equation}
The set~\eqref{eq5_4} for $c<0$ is shown in Fig.~\ref{figKChI}. Numerical
search for the critical values of the momentum map shows that the following
parts of the curves~\eqref{eq5_4} belong to the bifurcation diagram:
the line $f=0$ for $h\geqslant c$; the segment
$f=\frac{\gamma^2}{2}\bigl(1-\frac{\gamma^2}{8c^2}-\frac{h}{c}\bigr)$,
$\frac{4c^2-\gamma^2}{4c}\leqslant h\leqslant-\frac{4c^2+\gamma^2}{4c}$,
which touches the parabola $f=(h-c)^2$ at its lower end and the parabola
$f=(h+c)^2+\gamma^2$ at its upper end; the line $f=\gamma^2$ and the parabola
$f=(h-c)^2$ for $h\geqslant c-\gamma$, where $h=c-\gamma$ is the minimum of
the energy; and the parabola $f=(h+c)^2+\gamma^2$ for
$h\geqslant\min\{-c,\,-\gamma^2/(4c)\}$.

On the set $\{{\boldsymbol M}\cdot{\boldsymbol\alpha}=0,\ {\boldsymbol\alpha}^2=1\}$
it is convenient to use another form of the additional integral $F$ which
leads to a system of invariant relations. The new form of the additional
integral is
\begin{equation}\label{eq5_5}
  F_1=\bigl[c(M_1^2+M_2^2)+4c\gamma\alpha_1-4c^2\alpha_3^2+\gamma^2\bigr]^2+4c(\gamma M_3+2c M_1\alpha_3)^2.
\end{equation}
The functional relation between the integrals~\eqref{eq5_5}
and~\eqref{eq5_2} under conditions~\eqref{eq5_1} is established by the
identity
\begin{equation}\label{eq5_6}
  F_1=16c^2\bigl[F-(H-c)^2\bigr]+\bigl[4c(H-c)+\gamma^2\bigr]^2.
\end{equation}
The form $F_1$ makes it possible to single out a pair of invariant relations
and, in this case, to reduce the solution to elliptic quadratures. The phase
topology in the particular case $c=1$ was studied in detail
in~\cite{NikolRyabSok2026}, where explicit formulas for the invariant
relations leading to a solution in elliptic quadratures were also obtained.

\paragraph*{Invariant relations.}
Below we present the algebraic solution on the corresponding critical
subsystem for an arbitrary $c\neq0$, following the scheme of~\cite{RyabovMZ2027}.
Write the form~\eqref{eq5_5} as
\begin{equation}\label{eq6a_1}
F_1=Z_1^2+4c\,Z_2^2,\qquad
Z_1=c(M_1^2+M_2^2)+4c\gamma\alpha_1-4c^2\alpha_3^2+\gamma^2,\qquad
Z_2=\gamma M_3+2cM_1\alpha_3 .
\end{equation}
On the leaf $\Gamma=1$ the functions $Z_1$, $Z_2$ coincide with the functions
$Z_1$, $Z_2$ of Theorem~\ref{thmM} (Section~9) for $\lambda=\delta=0$.
Therefore the set
\begin{equation}\label{eq6a_2}
\mathcal{M}_{KC}=\{Z_1=0,\ Z_2=0\}\subset\{\Gamma=1,\ L=0\}
\end{equation}
is invariant. By the identity~\eqref{eq5_6}, on $\mathcal{M}_{KC}$ the
constants of the integrals satisfy
$16c^2\bigl[f-(h-c)^2\bigr]+\bigl[4c(h-c)+\gamma^2\bigr]^2=0$, i.e.,
$\mathcal{M}_{KC}$ lies over the line
\begin{equation}\label{eq6a_3}
f=\frac{\gamma^2}{2}\Bigl(1-\frac{\gamma^2}{8c^2}-\frac{h}{c}\Bigr)
=\frac{\gamma^2(\gamma^2+2b)}{16c^2}
\end{equation}
of the discriminant set~\eqref{eq5_4}. Here and below
\begin{equation}\label{eq6a_4}
b=4c^2-\gamma^2-4ch,\qquad \kappa=\sqrt{8c^2-b}=\sqrt{4c^2+\gamma^2+4ch}\,.
\end{equation}

\paragraph*{Algebraic solution and reduction to elliptic quadratures.}
We use the angular velocity $\omega_1=M_1/2$, $\omega_2=M_2/2$,
$\omega_3=M_3$. Expressing $\omega_1^2+\omega_2^2$ from $H=h$ and using
$\Gamma=1$, we find from $Z_1=0$
\begin{equation}\label{eq6a_5}
\alpha_2^2=\frac{b+2c\,\omega_3^2}{8c^2}.
\end{equation}
The linear system $Z_2=0$, $L=0$ gives
\begin{equation}\label{eq6a_6}
\omega_1=-\frac{\gamma\,\omega_3}{4c\,\alpha_3},\qquad
\omega_2=\frac{\omega_3\,(\gamma\alpha_1-2c\alpha_3^2)}{4c\,\alpha_2\alpha_3}.
\end{equation}
Substituting~\eqref{eq6a_5}, \eqref{eq6a_6} and $\alpha_3^2=1-\alpha_1^2-\alpha_2^2$
into $H=h$, we obtain an equation of degree four in $\alpha_1$; in terms of
$y=\alpha_1+\gamma/(4c)$ it is biquadratic (the odd powers of $y$ cancel).
The radical $\sqrt{b+2c\,\omega_3^2}$ in~\eqref{eq6a_5} is rationalized by the
auxiliary variable $u$:
\begin{equation}\label{eq6a_7}
\omega_3=\frac{2\sqrt{b}\,u}{1-2cu^2},\qquad
\alpha_2=\sigma_2\,\frac{\sqrt{b}\,(1+2cu^2)}{2\sqrt2\,c\,(1-2cu^2)},\qquad \sigma_2=\pm1 .
\end{equation}
After this substitution the discriminant of the biquadratic equation becomes
a perfect square, and its roots are
\begin{equation}\label{eq6a_8}
y^2=\Bigl(\alpha_1+\frac{\gamma}{4c}\Bigr)^2=\frac{2R_\pm(u)}{(1-2cu^2)^2},
\end{equation}
where
\begin{equation}\label{eq6a_9}
R_\pm(u)=\frac{4c^2\nu_\mp^2\,u^4-4c\,(\nu_+\nu_-+32c^2)\,u^2+\nu_\pm^2}{32c^2},
\qquad \nu_\pm=\gamma\pm\sqrt2\,\kappa .
\end{equation}
Thus all phase variables are expressed algebraically in terms of $u$:
\begin{equation}\label{eq6a_10}
\begin{array}{l}
\ds \alpha_1=-\frac{\gamma}{4c}+\sigma_1\frac{\sqrt{2R_\pm(u)}}{1-2cu^2},\qquad
\alpha_3=\sigma_3\sqrt{1-\alpha_1^2-\alpha_2^2},\qquad
\omega_3=\frac{2\sqrt{b}\,u}{1-2cu^2},
\end{array}
\end{equation}
with $\sigma_{1,3}=\pm1$, $\alpha_2$ given by~\eqref{eq6a_7}, and $\omega_1$,
$\omega_2$ given by~\eqref{eq6a_6}.

The Euler\,--\,Poisson equations give $\dot\omega_3=-\alpha_2(\gamma+4c\alpha_1)$.
Since $\omega_3'(u)=2\sqrt b\,(1+2cu^2)/(1-2cu^2)^2$ and
$\gamma+4c\alpha_1=4c\,y$, formulas~\eqref{eq6a_7}--\eqref{eq6a_8} yield
\begin{equation}\label{eq6a_11}
\Bigl(\frac{du}{dt}\Bigr)^2=R_\pm(u).
\end{equation}
The polynomial $R_\pm(u)$ is biquadratic (even of degree four); therefore,
\eqref{eq6a_11} is integrated by an elliptic quadrature
$t-t_0=\int du/\sqrt{R_\pm(u)}$, and all phase variables are algebraic
functions of $u$, i.e., of Jacobi elliptic functions of time.

\begin{rem}
Real motions on $\mathcal{M}_{KC}$ exist only for $0<b<8c^2$, i.e.,
$\bigl|4ch+\gamma^2\bigr|<4c^2$. Indeed, for $c<0$ and $b\le0$ the right-hand
side of~\eqref{eq6a_5} is nonpositive; for $c>0$ and $b<0$ the discriminant
of the biquadratic equation for $y^2$ is negative; for $b>8c^2$ the quantity
$\kappa$ is imaginary and $y^2$ is not real. Hence the
substitution~\eqref{eq6a_7} covers all real motions for both signs of $c$.
\end{rem}

\begin{rem}
For $c<0$ we have $u\in[-u_0,u_0]$, $u_0=1/\sqrt{2|c|}$. At $u=\pm u_0$ one
has $1+2cu^2=0$, hence $\alpha_2=0$, and the branches with $R_+$ and $R_-$
join; the projection of the trajectory to the plane $(\alpha_1,\omega_3)$ is a
closed curve passed in the time
$T=\int_{-u_0}^{u_0}du/\sqrt{R_+}+\int_{-u_0}^{u_0}du/\sqrt{R_-}$.
For $c>0$ the variable $u$ oscillates between two simple roots of one of the
polynomials $R_\pm$ inside $|u|<1/\sqrt{2c}$, and $T=2\int du/\sqrt{R_\pm}$
between these roots. The map
$(M_1,M_2,M_3,\alpha_1,\alpha_2,\alpha_3)\mapsto(-M_1,-M_2,M_3,\alpha_1,\alpha_2,-\alpha_3)$
preserves the Poisson bracket, the Hamiltonian and the set $\mathcal{M}_{KC}$.
Numerical integration of the equations of motion shows that after the time
$T$ the phase point passes into its image under this map (for $\delta=0$ the
axis of symmetry may pass through the horizontal position $\alpha_3=0$), so
that the motion of the body is periodic with the period $2T$.
\end{rem}

\begin{rem}
For $c=-p^2$ formulas~\eqref{eq6a_7}--\eqref{eq6a_11} coincide with the
case $\lambda=\delta=0$ of the formulas of~\cite{RyabovMZ2027}, where the
general case $\lambda\neq0$, $\delta\neq0$ is treated.
\end{rem}

\begin{rem}
The bifurcation diagram of the compact Kovalevskaya\,--\,Chaplygin case~I
for $c<0$ (Fig.~\ref{figKChI}) is strikingly similar to the bifurcation
diagram of the noncompact Goryachev case (Fig.~\ref{figGorNC}). In both cases
the diagram consists of two parabolas, of a segment of a straight line
touching both parabolas at its endpoints, and of two rays passing through the
vertices of the parabolas: compare the curves $f=(h-c)^2$,
$f=(h+c)^2+\gamma^2$, the segment of the line~\eqref{eq6a_3} and the rays $f=0$,
$f=\gamma^2$ with the parabolas $\pi_\pm$, the segment $l$ and the
half-lines $l_\pm$. For the Goryachev case, an explicit real algebraic
separation of variables is known: the solution reduces to hyperelliptic
quadratures given by the Abel\,--\,Jacobi equations with the
polynomial~\eqref{eq4_3}~\cite{Ryabov2011,Ryabov2014}. For the
Kovalevskaya\,--\,Chaplygin case, such a separation of variables has not been
found so far. The similarity of the two bifurcation diagrams suggests that a real
algebraic separation of variables for the Kovalevskaya\,--\,Chaplygin case can
be constructed in a similar way; we hope to obtain it in the near future.
\end{rem}

In a more general setting, in the presence of a singular potential
($\delta\neq 0$) and of gyroscopic forces ($\lambda\neq 0$), there also exists
a special form of the additional integral which makes it possible to single
out a critical subsystem and to reduce its integration to elliptic
quadratures (see Section~9 and~\cite{RyabovMZ2027}).

\section{The Kovalevskaya\,--\,Chaplygin Case, II}

Consider the configuration of a heavy top whose center of mass does not lie
on the axes of the quadratic potential, while the quadratic part of the
potential is still diagonal ($c_4 = 0$):
\begin{equation}\label{eq6_1}
  c_1=\gamma,\qquad c_2=\varepsilon,\qquad c_4=0,\qquad \delta=0,\qquad \lambda=0,\qquad c_3=c,\qquad a=1.
\end{equation}
The Hamiltonian $H$ and the additional integral $F$ take the form
\begin{equation}\label{eq6_2}
  \begin{array}{l}
  H=\dfrac{1}{4}(M_1^2+M_2^2)+\dfrac{1}{2}M_3^2+
  \gamma\alpha_1+\varepsilon\alpha_2+c(\alpha_1^2-\alpha_2^2),\\[4mm]
  F=\left[\dfrac{1}{4}(M_1^2-M_2^2)-\gamma\alpha_1+\varepsilon\alpha_2+c\alpha_3^2\right]^2+
  \left[\dfrac{1}{2}M_1M_2-\gamma\alpha_2-\varepsilon\alpha_1\right]^2.
  \end{array}
\end{equation}
The polynomial determining the discriminant set $\widetilde{\Sigma}$
according to~\eqref{eq1_11} is written as
\begin{equation}\label{eq6_3}
\mathcal{R}(s)=
  s \left[\left(2s^2+4 h s+2f-\gamma ^2-\varepsilon^2\right)^2-\left(4 c s+\gamma ^2+\varepsilon ^2\right)^2+16 c \gamma ^2 s\right],
\end{equation}
and the set $\widetilde{\Sigma}$ itself, which contains the bifurcation
diagram of the momentum map, is given by the equations
\begin{equation}\label{eq6_4}
  f=0,\qquad f=\gamma^2+\varepsilon^2,\qquad
  \left\{\begin{array}{l}
  \ds f=s^2+\frac{1}{2}(\gamma^2+\varepsilon^2)+
  \frac{s\bigl[4c(\gamma^2-\varepsilon^2)s-(\gamma^2+\varepsilon^2)^2\bigr]}{2w},\\[4mm]
  \ds h=-s+\frac{c(\gamma^2-\varepsilon^2-4cs)s}{w},\\[4mm]
  w^2=s^2\bigl[(4cs+\gamma^2+\varepsilon^2)^2-16c\gamma^2 s\bigr].
  \end{array}\right.
\end{equation}

Consider the curve given by the equation
\begin{equation}\label{eq6_5}
  w^2 = s^2 \left[ (4cs + \gamma^2 + \varepsilon^2)^2 - 16c\gamma^2s \right].
\end{equation}
In fact, it is a rational curve (of genus 0). Indeed, after the change
$t = w/s$ ($s \neq 0$) the equation reduces to
\begin{equation}\label{eq6_6}
  t^2 = 16c^2 s^2 + 8c(\varepsilon^2 - \gamma^2)s + (\gamma^2 + \varepsilon^2)^2,
\end{equation}
which defines a conic in the variables $(s, t)$. Since a conic admits a
rational parametrization, the original curve is birationally equivalent to a
line. The singular point $s = 0$, $w = 0$ is a node and does not change the
genus. Thus, the curve has genus~0 and admits a rational parametrization.

The conic~\eqref{eq6_6} has the rational point
$A=(0,\,\gamma^2 + \varepsilon^2)$. Drawing through it the pencil of lines
$t - (\gamma^2 + \varepsilon^2) = m s$, where $m$ is a free parameter, and
finding the second intersection point of a line with the conic, we obtain an
explicit rational parametrization of the curve~\eqref{eq6_5}:
\begin{equation}\label{eq6_7}
\begin{aligned}
s(m) &= \frac{8c(\varepsilon^2 - \gamma^2) - 2(\gamma^2+\varepsilon^2)m}{m^2 - 16c^2}, \\[2mm]
t(m) &= \frac{-(\gamma^2+\varepsilon^2)m^2 + 8c(\varepsilon^2 - \gamma^2)m - 16c^2(\gamma^2+\varepsilon^2)}{m^2 - 16c^2}, \qquad
w(m) = s(m)\, t(m).
\end{aligned}
\end{equation}
The parameter $m$ runs over the projective line; the values $m = \pm 4c$
correspond to the points at infinity of the conic. Formulas~\eqref{eq6_7}
define a birational correspondence between the curve and the line, which
confirms that its genus is zero.

For the bifurcation analysis, another rational parametrization of the
discriminant set is useful:
\begin{equation}\label{eq6_8}
  \left\{\begin{array}{l}
  \ds f=(\gamma-\varepsilon u)^2\left[\frac{1}{1+u^2}+\frac{(\varepsilon+\gamma u)^2}{16c^2 u^2}\right],\qquad
  \ds h=c-\frac{2c}{1+u^2}-\frac{(\varepsilon+\gamma u)(\gamma-\varepsilon u)}{4cu},\\[5mm]
  \ds s=\frac{(\varepsilon+\gamma u)(\gamma-\varepsilon u)}{4cu},\qquad
  \ds w=\frac{\gamma\varepsilon(1+u^2)(\varepsilon+\gamma u)(\gamma-\varepsilon u)}{4c u^2}.
  \end{array}\right.
\end{equation}
Both parametrizations define the same curve of genus~$0$; therefore, they are
related by a fractional linear transformation of the parameters, namely,
\begin{equation}\label{eq6_9}
m = 4c\, \frac{\varepsilon - \gamma u}{\varepsilon + \gamma u},
\qquad
u = \frac{\varepsilon}{\gamma}\, \frac{4c - m}{4c + m}.
\end{equation}
Substitution of either of these relations into~\eqref{eq6_7} (together with
the expressions for $f$ and $h$ from~\eqref{eq6_4}) leads to the
parametrization~\eqref{eq6_8}, which confirms their equivalence.

The first two equations of the discriminant set~\eqref{eq6_4} also make it
possible to single out critical subsystems in the form of invariant relations
and to reduce the solution to elliptic quadratures.

\begin{figure}[!ht]
  \centering
  \begin{minipage}[t]{0.5\textwidth}\centering\figplace{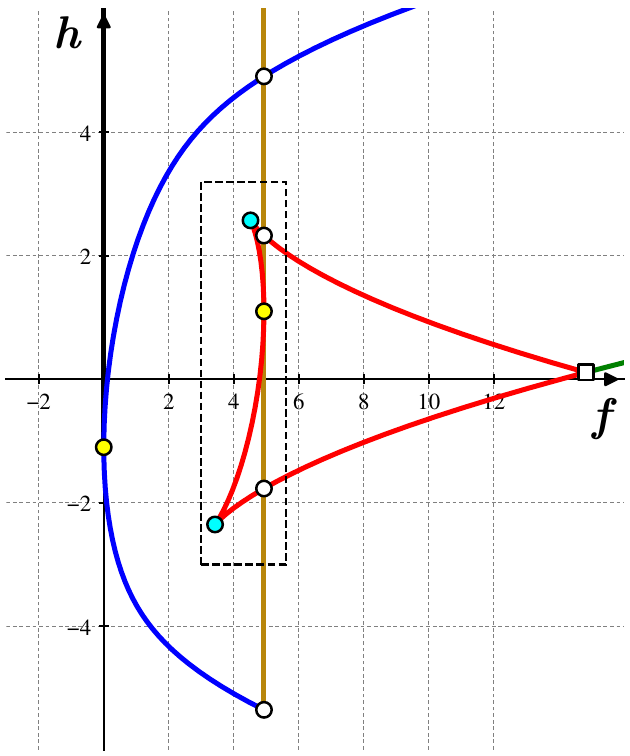}{width=\linewidth}\\(a)\end{minipage}\hfill
  \begin{minipage}[t]{0.5\textwidth}\centering\figplace{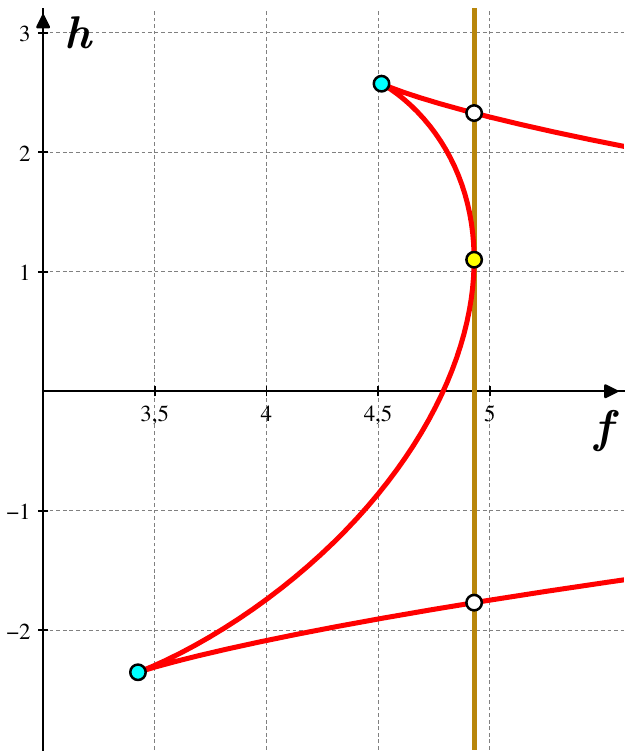}{width=\linewidth}\\(b)\end{minipage}
  \caption{The bifurcation diagram of the Kovalevskaya\,--\,Chaplygin case~II
  as a part of the discriminant $\widetilde{\Sigma}$ of the polynomial $\mathcal{R}(s)$
  (see~\cite{Ryabov1999}) for
  $\gamma=1.3$, $\varepsilon=1.8$, $c=3.5$ (a) and its enlarged fragment
  (b; the dashed rectangle in (a)). Curves: $f=0$ (black),
  $f=\gamma^2+\varepsilon^2$ (dark yellow), and the curve~\eqref{eq6_8} for
  $u\ge u_*$ (blue), $u_1\le u\le u_2$ (red) and $u_2<u<0$ (green).
  Yellow points are the points of tangency~\eqref{eq6_10}, cyan points are the cusps,
  white circles are the points of intersection, and the white square is the
  self-intersection point~\eqref{eq6_11}.}
  \label{figKChII}
\end{figure}

The parametrization~\eqref{eq6_8} makes it easy to find the special points of the
curve. At $u=\gamma/\varepsilon$ and $u=-\varepsilon/\gamma$ the curve touches the
lines $f=0$ and $f=\gamma^2+\varepsilon^2$ at the points
\begin{equation}\label{eq6_10}
  (f,h)=\Bigl(0,\ \frac{c(\gamma^2-\varepsilon^2)}{\gamma^2+\varepsilon^2}\Bigr),\qquad
  (f,h)=\Bigl(\gamma^2+\varepsilon^2,\ \frac{c(\varepsilon^2-\gamma^2)}{\gamma^2+\varepsilon^2}\Bigr),
\end{equation}
respectively. The cusps correspond to the real roots of the equation
$\gamma\varepsilon(1+u^2)^3+16c^2u^3=0$. If $\gamma\varepsilon\neq0$ and
$4c^4>\gamma^2\varepsilon^2$, the parameter values
$u_{1,2}=\bigl(-2c^2\mp\sqrt{4c^4-\gamma^2\varepsilon^2}\bigr)/(\gamma\varepsilon)$
give the same point of the plane, which is the self-intersection point
\begin{equation}\label{eq6_11}
  f_0=\frac{(4c^2+\gamma^2+\varepsilon^2)^2}{16c^2},\qquad
  h_0=\frac{\varepsilon^2-\gamma^2}{4c}.
\end{equation}
The bifurcation diagram of the momentum map, which is a part of the
discriminant set $\widetilde{\Sigma}$, is shown in Fig.~\ref{figKChII} for
$\gamma=1.3$, $\varepsilon=1.8$, $c=3.5$. It consists of the ray $f=0$,
$h\ge c(\gamma^2-\varepsilon^2)/(\gamma^2+\varepsilon^2)$; the ray
$f=\gamma^2+\varepsilon^2$, $h\ge h(u_*)$, where $u_*$ is the smallest positive
root of the equation $f(u)=\gamma^2+\varepsilon^2$; and the arcs of the
curve~\eqref{eq6_8} with $u\ge u_*$, $u_1\le u\le u_2$ and $u_2<u<0$.
The remaining parts of $\widetilde{\Sigma}$ do not enter the bifurcation diagram.

\section{The Kovalevskaya\,--\,Chaplygin\,--\,Yehia Case}

A generalization of the classical Chaplygin integral was proposed by
H.\,M.\,Yehia in 1987~\cite{Yehia1987}. That paper deals with the motion of a
heavy gyrostat whose gyrostatic momentum is directed along the axis of
dynamical symmetry, $\vec{\lambda}=(0,0,\lambda)$. The potential contains
terms linear and quadratic in the direction cosines, while the singular term
is absent ($\delta=0$).

The angular momentum and the angular velocity are related
by~\eqref{intro_M_omega}. The system admits three first integrals: the
energy integral, the geometric integral and the area integral,
\begin{equation}\label{eq7_2}
\begin{array}{l}
  H=\omega_1^2+\omega_2^2+\dfrac{1}{2}\omega_3^2+c_1\alpha_1+c_2\alpha_2+
  c_3(\alpha_1^2-\alpha_2^2)+2c_4\alpha_1\alpha_2=h,\qquad
  \Gamma=\alpha_1^2+\alpha_2^2+\alpha_3^2=1,\\[3mm]
  L=\dfrac{1}{2}\,{\boldsymbol M}\cdot{\boldsymbol\alpha}=\omega_1\alpha_1+\omega_2\alpha_2+\dfrac{1}{2}(\omega_3+\lambda)\alpha_3=\ell.
\end{array}
\end{equation}
On the zero level of the area integral ($\ell=0$) there exists an additional
first integral~\cite{Yehia1987}, which in terms of the components of the
angular velocity reads (cf.~\eqref{eq1_4} for $\delta=0$)
\begin{equation}\label{eq7_3}
\begin{array}{l}
  F=(\omega_1^2-\omega_2^2-c_1\alpha_1+c_2\alpha_2+c_3\alpha_3^2)^2+
  \bigl[2\omega_1\omega_2-(c_1\alpha_2+c_2\alpha_1)+c_4\alpha_3^2\bigr]^2\\[2mm]
  \qquad +2\lambda(\omega_3-\lambda)(\omega_1^2+\omega_2^2)
  \qquad -4\lambda\alpha_3\bigl[\omega_1(c_1+c_3\alpha_1+c_4\alpha_2)+
  \omega_2(c_2+c_4\alpha_1-c_3\alpha_2)\bigr]=f.
\end{array}
\end{equation}

\paragraph*{The center of mass on an axis of the quadratic potential.}
First we consider the configuration in which the center of mass lies on one
of the axes of the quadratic potential, $c_2=c_4=0$:
\begin{equation}\label{eq7_4}
c_1 = \gamma, \qquad c_2 = 0, \qquad c_3 = c,\qquad c_4 = 0, \qquad \delta = 0, \qquad \lambda \neq 0, \qquad a = 1.
\end{equation}
In this case the polynomial ${\mathcal R}(s)$ of degree five factors into
polynomials of degrees two and three in $s$:
\begin{equation}\label{eq7_6}
\begin{array}{l}
  {\mathcal R}(s)=
  -\Bigl[s^2+2\bigl(h+c+\frac{\lambda^2}{2}\bigr)s+f+2\lambda^2(h+c)-\gamma^2\Bigr]\\[2mm]
  \qquad\times\Bigl[s^3+2\bigl(h-c+\frac{\lambda^2}{2}\bigr)s^2+
  \bigl[f+2\lambda^2(h-c)\bigr]s+\gamma^2\lambda^2\Bigr].
\end{array}
\end{equation}
The discriminant set of the polynomial~\eqref{eq7_6} consists of the
surfaces
\begin{equation}\label{eq7_7}
  \begin{array}{l}
  {\mathcal D}_1:\quad f=\gamma^2,\qquad
  {\mathcal D}_2:\quad f=\gamma^2+\Bigl(h+c-\dfrac{\lambda^2}{2}\Bigr)^2,\\[3mm]
  {\mathcal D}_3:\quad \bigl[4 c(h-c)+\gamma^2\bigr]^2+4c\lambda^2\bigl[8c(h+c)+\gamma^2\bigr]-
  16c^2\bigl[(h-c)^2-f\bigr]=0,
  \end{array}
\end{equation}
and of the surface of multiple roots of the cubic factor
\begin{equation}\label{eq7_8}
\begin{array}{l}
{\mathcal D}_4:\quad 4f^2(d^2 - f)- 4d\bigl[f(4d^2 - 5f) + (9f - 8d^2)\gamma^2\bigr]\lambda^2\\[2mm]
\qquad + \bigl[16d^4 - 32f d^2 + f^2 + 6(3f + 4d^2)\gamma^2 - 27\gamma^4\bigr]\lambda^4
 + 4d(4d^2 - f - 3\gamma^2)\lambda^6+ 4(d^2 - \gamma^2)\lambda^8=0,
\end{array}
\end{equation}
where $d = c - h$. The surface ${\mathcal D}_4$ admits a parametric
representation similar to~\eqref{eq3_6}:
\begin{equation}\label{eq7_9}
  \mathcal{D}_4:\quad
  f=(s+\lambda^2)^2-\frac{\gamma^2\lambda^2(2s+\lambda^2)}{s^2},\qquad
  h=c-\frac{\lambda^2}{2}-s+\frac{\gamma^2\lambda^2}{2s^2}.
\end{equation}
For $\gamma^2=1$ the parametrization~\eqref{eq7_9} differs from the
parametric component of~\eqref{eq3_6} only by the shift of $h$ by the
constant $c$; as shown in Section~4, this component generalizes the Appelrot
classes~I--III. Here the spectral parameter $s$ is the value of the partial
integral $S$ in the critical subsystem corresponding to the surface
${\mathcal D}_4$ (see~\eqref{eq7_11i} below).

Over each of the components $\mathcal{D}_1$--$\mathcal{D}_4$ we single out a
critical subsystem given by invariant relations (we do not claim that these
subsystems exhaust the critical points lying over the corresponding
components), and in each case the motion reduces to elliptic quadratures. We consider them in the
order $\mathcal{D}_1$, $\mathcal{D}_2$, $\mathcal{D}_3$, $\mathcal{D}_4$ and use
the components of the angular velocity $\omega_1=M_1/2$, $\omega_2=M_2/2$,
$\omega_3=M_3-\lambda$ together with $\boldsymbol\alpha$. For the
Hamiltonian~\eqref{eq7_2} with the parameters~\eqref{eq7_4} the
Euler\,--\,Poisson equations ($\dot Z=\{H,Z\}$) read
\begin{equation}\label{eq7_EP}
\begin{array}{lll}
\ds\dot\omega_1=\tfrac12\,\omega_2(\omega_3-\lambda)+c\,\alpha_2\alpha_3, &
\ds\dot\omega_2=-\tfrac12\,\omega_1(\omega_3-\lambda)+\tfrac12(\gamma+2c\alpha_1)\alpha_3, &
\ds\dot\omega_3=-\alpha_2(\gamma+4c\alpha_1),\\[3mm]
\dot\alpha_1=\alpha_2\omega_3-\alpha_3\omega_2, &
\dot\alpha_2=\alpha_3\omega_1-\alpha_1\omega_3, &
\dot\alpha_3=\alpha_1\omega_2-\alpha_2\omega_1 .
\end{array}
\end{equation}

\paragraph*{The critical subsystem of $\mathcal{D}_1$.}
The line $\mathcal{D}_1$: $f=\gamma^2$ is the image of the set
\begin{equation}\label{eq7_11o}
\mathcal{M}_1:\quad \omega_1=0,\qquad \omega_2=0,\qquad \alpha_3=0 .
\end{equation}
This set is invariant, since by~\eqref{eq7_EP} the derivatives
$\dot\omega_1$, $\dot\omega_2$, $\dot\alpha_3$ are linear homogeneous functions
of $\omega_1$, $\omega_2$, $\alpha_3$ and vanish on~\eqref{eq7_11o}. On
$\mathcal{M}_1$ the relation $L=0$ holds identically,
$F=\gamma^2(\alpha_1^2+\alpha_2^2)=\gamma^2$ and $dF=\gamma^2d\Gamma$; hence $dF$
vanishes on the level $\{L=0,\ \Gamma=1\}$, and every point of $\mathcal{M}_1$
is critical (with $dF=\kappa\,dH$, $\kappa=0$). The motions on $\mathcal{M}_1$
are pendulum-like rotations about the horizontal axis $Oe_3$. Putting
$\alpha_1=\cos\varphi$, $\alpha_2=\sin\varphi$, we obtain $\omega_3=-\dot\varphi$
and
\begin{equation}\label{eq7_11p}
\ddot\varphi=\sin\varphi\,(\gamma+4c\cos\varphi),\qquad
\frac12\,\dot\varphi^2+\gamma\cos\varphi+c\cos2\varphi=h .
\end{equation}
For $x=\alpha_1=\cos\varphi$ this gives the elliptic quadrature
\begin{equation}\label{eq7_11q}
\Bigl(\frac{dx}{dt}\Bigr)^2=2(1-x^2)\bigl(h+c-\gamma x-2cx^2\bigr),\qquad
\omega_3=\pm\sqrt{2\bigl(h+c-\gamma x-2cx^2\bigr)} .
\end{equation}
Real motions exist for $h\geqslant h_{\min}=\min_{|x|\leqslant1}\bigl(\gamma x+c(2x^2-1)\bigr)$,
i.e., $h_{\min}=-c-\gamma^2/(8c)$ for $c>0$, $|\gamma|\leqslant4c$, and
$h_{\min}=c-|\gamma|$ otherwise; so the bifurcation diagram contains the ray
$f=\gamma^2$, $h\geqslant h_{\min}$, of the line $\mathcal{D}_1$. For $c=0$,
$\gamma=1$ this is the ray $f=1$, $h\geqslant-1$, of Fig.~\ref{figKY}. The same
set~\eqref{eq7_11o} is invariant for the parameters~\eqref{eq7_12} below; there
$F=\gamma^2+\varepsilon^2$ on it, and its image is the line~\eqref{eq7_14}.

\paragraph*{The critical subsystems of $\mathcal{D}_2$ and $\mathcal{D}_3$.}
The surfaces ${\mathcal D}_2$ and ${\mathcal D}_3$ carry critical subsystems
defined by pairs of invariant relations, which leads to elliptic
quadratures. For the surface $\mathcal{D}_2$,
\begin{equation}\label{eq7_10}
  {\mathcal M}_{2}:\quad \omega_2=0,\qquad \Phi:=\alpha_3(2c\alpha_1+\gamma)-\omega_1(\omega_3-\lambda)=0;
\end{equation}
for the surface $\mathcal{D}_3$,
\begin{equation}\label{eq7_11}
  {\mathcal M}_3:\quad
  \begin{array}{l}
  Z_1:=4c\bigl(\omega_1^2+\omega_2^2+\lambda\omega_3\bigr)+(2c\alpha_1+\gamma)^2+4c^2(\alpha_2^2-1)=0,\\[2mm]
  Z_2:=4c\,\omega_1\alpha_3+\gamma(\omega_3+\lambda)-2\lambda(\gamma+2c\alpha_1)=0.
  \end{array}
\end{equation}
The set~\eqref{eq7_11} is the particular case $\delta=0$ of the invariant
set $\mathcal{M}$ constructed in Section~9 (see Theorem~\ref{thmM}), and the
surface ${\mathcal D}_3$ coincides with the component $\mathcal{D}_1$
of~\eqref{eq9_10} for $\delta=0$.

\paragraph*{Invariance of the sets $\mathcal{M}_2$ and $\mathcal{M}_3$.}
By~\eqref{eq7_EP}, along the trajectories
\begin{equation}\label{eq7_11a}
\dot \omega_2=\frac12\,\Phi,\qquad
\dot\Phi=2c\alpha_2L+\frac{1}{2}\,\omega_2\bigl[2\gamma\alpha_1+4c(\alpha_1^2-\alpha_2^2-\alpha_3^2)-(\omega_3-\lambda)^2\bigr],
\end{equation}
\begin{equation}\label{eq7_11b}
\dot Z_1=4c\,\alpha_2Z_2,\qquad \dot Z_2=-\alpha_2Z_1+4c\,\omega_2L+4c^2\alpha_2(\Gamma-1).
\end{equation}
Hence, on the level $\Gamma=1$, $L=0$ the right-hand sides vanish on the sets~\eqref{eq7_10}
and~\eqref{eq7_11}, respectively, and these sets are invariant. For
$\mathcal{M}_3$ this is Theorem~\ref{thmM} of Section~9 with $\delta=0$.
Substituting the solutions of~\eqref{eq7_10} and~\eqref{eq7_11} into the
integral~\eqref{eq7_3}, we obtain $F=\gamma^2+(h+c-\lambda^2/2)^2$ and the
equation of $\mathcal{D}_3$, respectively; thus $\mathcal{M}_2$ and
$\mathcal{M}_3$ are the critical subsystems of the surfaces $\mathcal{D}_2$
and $\mathcal{D}_3$.

\paragraph*{Elliptic quadratures on $\mathcal{M}_2$.}
Introduce the auxiliary variable $p=\omega_1/\alpha_3$. Solving the equations
$L=0$, $\Phi=0$ and $H=h$ on $\mathcal{M}_2$, we express all phase variables
in terms of $p$:
\begin{equation}\label{eq7_11c}
\begin{array}{l}
\ds \omega_2=0,\qquad
\alpha_1=-\frac{\gamma+2\lambda p}{2(p^2+c)},\qquad
\omega_3=\frac{\lambda p^2+\gamma p-\lambda c}{p^2+c},\qquad
\alpha_3^2=\frac{2h+2c-\lambda^2}{2(p^2+c)},\\[4mm]
\ds \omega_1=p\,\alpha_3,\qquad \alpha_2=\frac{\dot p}{p^2+c}.
\end{array}
\end{equation}
Indeed, the equations of motion give $\dot p=\alpha_2(p^2+c)$,
while the geometric integral yields
$\alpha_2^2=1-\alpha_1^2-\alpha_3^2=\mathcal{P}(p)/(p^2+c)^2$. Hence
\begin{equation}\label{eq7_11d}
\Bigl(\frac{dp}{dt}\Bigr)^2=\mathcal{P}(p),\qquad
\mathcal{P}(p)=p^4-\Bigl(h-c+\frac{\lambda^2}{2}\Bigr)p^2-\gamma\lambda p-\frac{\gamma^2}{4}-c\Bigl(h-\frac{\lambda^2}{2}\Bigr),
\end{equation}
and the motion on $\mathcal{M}_2$ is given by the elliptic quadrature
$t-t_0=\int dp/\sqrt{\mathcal{P}(p)}$. Real motions correspond to the
intervals of $p$ where $(2h+2c-\lambda^2)/(p^2+c)>0$ and
$\mathcal{P}(p)\geqslant0$.

For $c=0$ the relations~\eqref{eq7_10} become $\omega_2=0$,
$\gamma\alpha_3=\omega_1(\omega_3-\lambda)$, and the curve $\mathcal{D}_2$
becomes $f=\gamma^2+(h-\lambda^2/2)^2$ (cf.~\eqref{eq3_6} for $\gamma^2=1$).
These are the invariant relations of the Kovalevskaya gyrostat generalizing
the fourth Appelrot class; the corresponding motions were found by
P.\,V.\,Kharlamov in 1971~\cite{KharlamovPV1971}. Thus the critical
subsystem $\mathcal{M}_2$ is a further generalization of the fourth Appelrot
class to the case of the quadratic potential ($c\neq0$), and
formulas~\eqref{eq7_11c}, \eqref{eq7_11d} give its explicit solution.

\paragraph*{Elliptic quadratures on $\mathcal{M}_3$.}
Put $k^2=2h-2c+\lambda^2+\gamma^2/(2c)$ ($k\neq0$). Eliminating $\omega_1^2+\omega_2^2$
from $H=h$ and $Z_1=0$, we obtain $4c\,\alpha_2^2=(\omega_3-\lambda)^2-k^2$.
This relation is uniformized by the auxiliary variable $u$:
\begin{equation}\label{eq7_11e}
\omega_3=\lambda+k\,\frac{1+u^2}{1-u^2},\qquad
\alpha_2=\sigma_2\,\frac{k\,u}{\sqrt{c}\,(1-u^2)}.
\end{equation}
The remaining equations $Z_2=0$, $L=0$, $\Gamma=1$ lead to a quadratic
equation for $2c\alpha_1(2c\alpha_1+\gamma)$ whose discriminant is
proportional to $(\omega_3-\lambda)^2-k^2$; therefore, after the
substitution~\eqref{eq7_11e} all phase variables are expressed in terms of
$u$ and of the square root of a polynomial of degree four:
\begin{equation}\label{eq7_11f}
\begin{array}{l}
\ds \alpha_1=-\frac{\gamma}{4c}+\sigma_1\frac{\sqrt{\mathcal{Q}(u)}}{\sqrt{c}\,(1-u^2)},\qquad
\alpha_3=\sigma_3\sqrt{1-\alpha_1^2-\alpha_2^2},\\[4mm]
\ds \omega_1=\frac{4c\lambda\alpha_1-\gamma(\omega_3-\lambda)}{4c\,\alpha_3},\qquad
\omega_2=-\frac{2\omega_1\alpha_1+(\omega_3+\lambda)\alpha_3}{2\alpha_2},
\end{array}
\end{equation}
where $\sigma_{1,2,3}=\pm1$ and
\begin{equation}\label{eq7_11g}
\begin{array}{l}
\ds\mathcal{Q}(u)=\Bigl(c+\frac{\gamma^2}{16c}\Bigr)(1-u^2)^2-k^2u^2-\frac{2c\lambda}{k}\,(u^4-1)
+\nu\,u(u^2-1),\\[4mm]
\ds\nu^2=\frac{(k^2+4c)(16c^2\lambda^2-\gamma^2k^2)}{4c\,k^2}
\end{array}
\end{equation}
(both signs of $\nu$ are admissible and correspond to the two roots of the
quadratic equation). The equation
$\dot\omega_3=-\alpha_2(\gamma+4c\alpha_1)$ and the formulas~\eqref{eq7_11e},
\eqref{eq7_11f} give
\begin{equation}\label{eq7_11h}
\Bigl(\frac{du}{dt}\Bigr)^2=\mathcal{Q}(u),
\end{equation}
so that the motion on $\mathcal{M}_3$ is reduced to the elliptic quadrature
$t-t_0=\int du/\sqrt{\mathcal{Q}(u)}$. For $c>0$, $k^2>0$ the formulas are
real for real $u$; for $c<0$, $k^2>0$ the substitution $u={\rm i}\,v$ makes
them real, and $(dv/dt)^2=-\mathcal{Q}({\rm i}\,v)$.

\paragraph*{The critical subsystem of $\mathcal{D}_4$.}
It follows from~\eqref{eq7_9} that $df/ds=-2(s+\lambda^2)\,dh/ds$, where
$dh/ds=-1-\gamma^2\lambda^2/s^3$. Accordingly, the critical points whose images
lie on $\mathcal{D}_4$ are the points of the level $\{L=0,\ \Gamma=1\}$ at which
$dF+2(s+\lambda^2)\,dH=0$, i.e., the zeros of the Hamiltonian vector field of the
function $F+2(s+\lambda^2)H$. To describe these points, consider the function
\begin{equation}\label{eq7_11i}
S=\frac{\gamma\lambda\,\alpha_3}{2\,\omega_1} .
\end{equation}
Along the trajectories on the level $L=0$
\begin{equation}\label{eq7_11j}
\alpha_3^2\,\frac{d}{dt}\Bigl(\frac{\omega_1}{\alpha_3}\Bigr)=\Psi,\qquad
\Psi=(\omega_1^2-\omega_2^2+c\,\alpha_3^2)\,\alpha_2-2\omega_1\omega_2\alpha_1-\lambda\omega_2\alpha_3,
\end{equation}
so that $S$ is constant along a trajectory if and only if $\Psi=0$ on it.

We follow the approach of E.\,I.\,Kharlamova and P.\,V.\,Kharlamov~\cite{KharlamovaKharlamov1969}, based on invariant relations,
and look for motions with $\omega_1=p\,\alpha_3$, $p={\rm const}$. Introduce the complex
variables $w=p+{\rm i}\,q=(\omega_1+{\rm i}\,\omega_2)/\alpha_3$, $a=\alpha_1+{\rm i}\,\alpha_2$ and
$T=\alpha_3^2$. On the level $L=0$ we have $\omega_3=-\lambda-2\,{\rm Re}(\bar w a)$, and the
equations~\eqref{eq7_EP} take the form
\begin{equation}\label{eq7_11k}
\dot w={\rm i}\Bigl[(w^2+c)\,\bar a+\lambda w+\frac{\gamma}{2}\Bigr],\qquad
\dot a={\rm i}\,(T w-\omega_3 a),\qquad
\dot T=-2T\,{\rm Im}(\bar w a).
\end{equation}
The real part of the first equation is~\eqref{eq7_11j}, ${\rm Re}\,\dot w=\Psi/T$; its
imaginary part is the equation of motion for $q$:
$\dot q=(p^2+c-q^2)\,\alpha_1+2p\,q\,\alpha_2+\lambda p+\gamma/2$.
The first invariant relation $\omega_1=p\,\alpha_3$ requires $\Psi=0$. Differentiating
$\Psi/\alpha_3^2$ by virtue of~\eqref{eq7_11k} on the set $\{\omega_1=p\,\alpha_3,\ \Psi=0,\ L=0\}$ with $\dot p=0$,
we obtain
\[
\frac{d}{dt}\Bigl(\frac{\Psi}{\alpha_3^2}\Bigr)=-\frac{p^2+c+q^2}{2(p^2+c-q^2)}\,
\bigl[(\gamma+2\lambda p)(2p\,\alpha_1+\lambda)-2p\,\alpha_3^2(p^2+c-q^2)\bigr],
\]
so that $\Psi$ is preserved only if the expression in brackets vanishes; if it does, then
$(\gamma+2\lambda p)\,\Psi=\alpha_3^2(p^2+c-q^2)\bigl[(\gamma+2\lambda p)\,\alpha_2-2p\,\omega_2\alpha_3\bigr]$. Thus, for a fixed
$s$ and $p=\gamma\lambda/(2s)$ we arrive at the three relations
\begin{equation}\label{eq7_11l}
\begin{array}{l}
G_1=\omega_1-p\,\alpha_3=0,\qquad
G_2=(\gamma+2\lambda p)\,\alpha_2-2p\,\omega_2\alpha_3=0,\\[2mm]
G_3=(\gamma+2\lambda p)(2p\,\alpha_1+\lambda)-2p\bigl[(p^2+c)\,\alpha_3^2-\omega_2^2\bigr]=0 .
\end{array}
\end{equation}

\emph{Invariance of the relations~\eqref{eq7_11l}.} A direct computation of the derivatives $\dot G_i=\{H,G_i\}$ by~\eqref{eq7_EP} gives
\[
\begin{array}{l}
\alpha_3\dot G_1=(p\,\alpha_2\alpha_3-\omega_2\alpha_1)\,G_1+\Bigl(\alpha_1+\dfrac{\lambda}{2p}\Bigr)G_2-\dfrac{\alpha_2}{2p}\,G_3+\omega_2L,\\[3mm]
\alpha_3\dot G_2=B\,G_1+2\omega_2\alpha_1\,G_2+\alpha_1\alpha_3\,G_3+2\bigl(p^2\alpha_3^2-(\gamma+2\lambda p)\,\alpha_1\bigr)L,\\[2mm]
\dot G_3=2\bigl[p\,\omega_2(\lambda-\omega_3-2p\,\alpha_1)+2p(p^2+c)\,\alpha_2\alpha_3\bigr]G_1
+2p\,(\omega_3+2p\,\alpha_1+\lambda)\,G_2-2p\,\alpha_2\,G_3+4p^2\omega_2L,
\end{array}
\]
where $B=2p\,\omega_2\alpha_2\alpha_3+p\,\omega_3\alpha_3^2-2p^2\alpha_1\alpha_3^2+2(\gamma+2\lambda p)\,\alpha_1^2+(\gamma+\lambda p)\,\alpha_3^2$.
Eliminating the constant $p=\omega_1/\alpha_3$ we obtain $G_1=0$, $\alpha_3G_2=\Psi_1$, $\alpha_3^2G_3=\Psi_2$, where
\begin{equation}\label{eq7_11psi}
\begin{array}{l}
\Psi_1=(\gamma\alpha_3+2\lambda\omega_1)\,\alpha_2-2\omega_1\omega_2\alpha_3,\\[2mm]
\Psi_2=(\gamma\alpha_3+2\lambda\omega_1)(2\omega_1\alpha_1+\lambda\alpha_3)-2\omega_1\alpha_3(\omega_1^2-\omega_2^2+c\,\alpha_3^2);
\end{array}
\tag{8.25a}
\end{equation}
in the complex variables $\Psi_2+2{\rm i}\,\omega_1\Psi_1=T\,\Theta$ with $\Theta=(\gamma+2\lambda p)(2p\,a+\lambda)-2p\,T\,(w^2+c)$.

\begin{prp}\label{prpM4}
Let $\alpha_3\,\omega_1(\gamma\alpha_3+2\lambda\omega_1)\neq0$. Then
\begin{enumerate}
\item[(a)] for every $s$ the set $\mathcal{M}_4(s)=\{G_1=G_2=G_3=0,\ L=0,\ \Gamma=1\}$ is a one-dimensional invariant set, and $S=s$ on it;
\item[(b)] the set $\mathcal{M}_4=\bigcup_s\mathcal{M}_4(s)$ is two-dimensional and is defined on the level $\{L=0,\ \Gamma=1\}$ by the system of two
invariant relations
\begin{equation}\label{eq7_11sys}
\left\{
\begin{array}{l}
\Psi_1=0,\\[1mm]
\Psi_2=0
\end{array}
\right.
\tag{8.25b}
\end{equation}
with $\Psi_1$, $\Psi_2$ given by~\eqref{eq7_11psi}; these relations do not contain the parameters of the solution, and the function $S$
is a partial integral on $\mathcal{M}_4$;
\item[(c)] the functions $\Psi_1$, $\Psi_2$ are not first integrals: their derivatives vanish only on the set $\{\Psi_1=\Psi_2=0,\ L=0\}$.
\end{enumerate}
\end{prp}

\begin{proofn}
(a) On the level $L=0$ the right-hand sides of the formulas for $\dot G_i$ are linear homogeneous in $G_1,G_2,G_3$. Along any trajectory
the vector $(G_1,G_2,G_3)$ therefore satisfies a linear homogeneous system of differential equations with coefficients
that are known functions of time, and by the uniqueness theorem it vanishes identically if it vanishes at the initial
moment. Thus the set~\eqref{eq7_11l} is invariant; the geometric integral is not used. The five equations
$G_1=G_2=G_3=L=\Gamma-1=0$ define a one-dimensional set, and on it $\omega_1/\alpha_3=p=\gamma\lambda/(2s)$, i.e., $S=s$
by~\eqref{eq7_11i}.

(b) A point satisfying~\eqref{eq7_11sys} belongs to $\mathcal{M}_4(s)$ with $s=\gamma\lambda\alpha_3/(2\omega_1)$, and its trajectory remains
in $\mathcal{M}_4(s)\subset\mathcal{M}_4$ by (a). The functions $\Psi_1$, $\Psi_2$ are linear in $\alpha_2$ and $\alpha_1$ with the nonzero
coefficients $\gamma\alpha_3+2\lambda\omega_1$ and $2\omega_1(\gamma\alpha_3+2\lambda\omega_1)$, hence they are independent and $\mathcal{M}_4$ is
two-dimensional.

(c) We derive the derivatives of $\Psi_1$, $\Psi_2$ explicitly. Put
\[
\begin{array}{l}
K=\gamma\alpha_3+2\lambda\omega_1,\qquad D=\omega_1^2-\omega_2^2+c\,\alpha_3^2,\qquad R=\lambda\alpha_2-\omega_2\alpha_3,\\[1mm]
N=\gamma\alpha_1\alpha_3+4\lambda\omega_1\alpha_1+\lambda^2\alpha_3-\alpha_3\bigl(3\omega_1^2-\omega_2^2+c\,\alpha_3^2\bigr).
\end{array}
\]
We use the following facts: (i) outside the level $L=0$ formula~\eqref{eq7_11j} reads
$\alpha_3^2\,\frac{d}{dt}(\omega_1/\alpha_3)=\Psi+\omega_2L$; (ii) the polynomial identity $K\Psi=D\,\Psi_1-\omega_2\Psi_2$;
(iii) $\partial_pG_2=2R$ and $\alpha_3\,\partial_pG_3=2N$ at $p=\omega_1/\alpha_3$; (iv) $\dot\alpha_3=\alpha_1\omega_2-\alpha_2\omega_1$.
At every point put $p=\omega_1/\alpha_3$; then $\Psi_1=\alpha_3G_2(x;p)$, $\Psi_2=\alpha_3^2G_3(x;p)$, and by the chain rule
\[
\dot\Psi_1=\dot\alpha_3\,G_2+\alpha_3\bigl(\dot G_2\big|_{p}+\partial_pG_2\,\dot p\bigr),\qquad
\dot\Psi_2=2\alpha_3\dot\alpha_3\,G_3+\alpha_3^2\bigl(\dot G_3\big|_{p}+\partial_pG_3\,\dot p\bigr),
\]
where $\dot G_i|_p$ are the derivatives at constant $p$, i.e., the above formulas for $\dot G_2$, $\dot G_3$ with $G_1=0$.
Substituting $G_2=\Psi_1/\alpha_3$, $G_3=\Psi_2/\alpha_3^2$, $\dot p=(\Psi+\omega_2L)/\alpha_3^2$, multiplying by $\alpha_3K$ and
replacing $K\Psi$ by (ii), we arrive at the identities
\[
\alpha_3(\gamma\alpha_3+2\lambda\omega_1)\,\dot\Psi_i=A_{i1}\Psi_1+A_{i2}\Psi_2+A_{i3}L,\qquad i=1,2,
\]
with the polynomial coefficients
\[
\begin{array}{ll}
A_{11}=K(3\alpha_1\omega_2-\alpha_2\omega_1)+2RD, & A_{21}=2\omega_1K(\alpha_3\omega_3+2\omega_1\alpha_1+\lambda\alpha_3)+2ND,\\[1mm]
A_{12}=K\alpha_1-2\omega_2R, & A_{22}=2K(\alpha_1\omega_2-2\alpha_2\omega_1)-2\omega_2N,\\[1mm]
A_{13}=2K\bigl(\alpha_3\omega_1^2-K\alpha_1+\omega_2R\bigr), & A_{23}=2\omega_2K\bigl(2\omega_1^2\alpha_3+N\bigr).
\end{array}
\]
The coefficients $A_{ij}$ are, in general, nonzero. Hence $\dot\Psi_1=\dot\Psi_2=0$ holds not everywhere but only on the set
$\{\Psi_1=\Psi_2=0,\ L=0\}$ itself.
\end{proofn}

\emph{Critical points.} If $\omega_1$, $\alpha_1$, $\alpha_2$, $\omega_3$ are expressed
by means of~\eqref{eq7_11l} and $L=0$ (see~\eqref{eq7_11m} below), then a direct calculation gives
\[
H-h(s)=\Bigl(c+\frac{\gamma^2\lambda^2}{2s^2}\Bigr)(\Gamma-1),\qquad
F-f(s)=-\frac{\gamma^2\lambda^2(2s+\lambda^2)}{s^2}\,(\Gamma-1)
\]
with the functions~\eqref{eq7_9}; hence $H=h(s)$, $F=f(s)$ on $\mathcal{M}_4(s)$. Further, for
$G_s=F+2(s+\lambda^2)H$ on the same set (again without using $\Gamma=1$) the Lagrange conditions hold with explicit
multipliers:
\[
\frac{\partial G_s}{\partial\mathbf M}=\mu\,\boldsymbol\alpha,\qquad
\frac{\partial G_s}{\partial\boldsymbol\alpha}=\mu\,\mathbf M+\nu\,\boldsymbol\alpha,\qquad
\mu=-2c\lambda\,\alpha_3,\qquad \nu=4c(s+\lambda^2)-\frac{2\gamma^2\lambda^2}{s},
\]
where $\mathbf M=(2\omega_1,2\omega_2,\omega_3+\lambda)$. Therefore the vector field of
$G_s$ vanishes on $\mathcal{M}_4(s)$, i.e., $dF=-2(s+\lambda^2)\,dH$ on the symplectic leaf, and the rank of the momentum map drops. Hence $\mathcal{M}_4$ consists of critical points whose
images lie on $\mathcal{D}_4$, and the value of the partial integral $S$ is the parameter $s$ of~\eqref{eq7_9}.

\emph{Reduction to an elliptic quadrature.} On $\mathcal{M}_4(s)$ we have $\gamma+2\lambda p=\gamma(s+\lambda^2)/s$, and the
relations $G_2=G_3=0$ (i.e., $\Theta=0$) give $a$ explicitly in terms of $w$ and $T$.
Substituting it into the equation for $q$ we find that $T$ is linear in $\dot q$. As a result,
all phase variables are rational functions of $q$ and $\dot q$:
\begin{equation}\label{eq7_11m}
\begin{array}{l}
\ds \alpha_3^2=\frac{s+\lambda^2}{A(q)}\Bigl[p^2+c-q^2+\frac{\gamma}{s}\,\dot q
-\frac{\gamma^2(s+\lambda^2)}{2s^2}\Bigr],\qquad
\alpha_1+{\rm i}\,\alpha_2=\frac{s}{\gamma}\Bigl[\frac{\alpha_3^2\,\bigl((p+{\rm i}\,q)^2+c\bigr)}{s+\lambda^2}-1\Bigr],\\[5mm]
\ds \omega_1=p\,\alpha_3,\qquad \omega_2=q\,\alpha_3,\qquad \omega_3=-\lambda-2(p\,\alpha_1+q\,\alpha_2),
\end{array}
\end{equation}
where $A(q)=(p^2+q^2)^2+2c(p^2-q^2)+c^2=\bigl|(p+{\rm i}\,q)^2+c\bigr|^2$.
The remaining condition $\Gamma=1$ is a quadratic equation for $\alpha_3^2$; after the
substitution of~\eqref{eq7_11m} it becomes $\gamma^2(s+\lambda^2)^2(\dot q^2-\mathcal{Q}_4(q))/A(q)=0$, i.e.,
\begin{equation}\label{eq7_11n}
\Bigl(\frac{dq}{dt}\Bigr)^2=\mathcal{Q}_4(q),\qquad
\mathcal{Q}_4(q)=q^4+(s-2c+2p^2)\,q^2+(p^2+c)^2-c(s+\lambda^2)
+\frac{\gamma^2}{4}\Bigl(1+\frac{\lambda^2}{s}\Bigr).
\end{equation}
Thus the motion on $\mathcal{M}_4$ reduces to the elliptic quadrature
$t-t_0=\int dq/\sqrt{\mathcal{Q}_4(q)}$ with the biquadratic polynomial
$\mathcal{Q}_4$; real motions correspond to the intervals of $q$ where
$\mathcal{Q}_4(q)\geqslant0$ and $0\leqslant\alpha_3^2\leqslant1$.

For $c=0$, $\gamma=1$ the curve~\eqref{eq7_9} becomes the parametric component
of~\eqref{eq3_6}, which generalizes the Appelrot classes~I--III, and the
formulas~\eqref{eq7_11i}--\eqref{eq7_11n} (with $A(q)=(p^2+q^2)^2$) describe
the corresponding motions of the Kovalevskaya gyrostat, i.e., the solution
of E.\,I.\,Kharlamova and P.\,V.\,Kharlamov~\cite{KharlamovaKharlamov1969,
KharlamovPV1971}. Hence the critical subsystem $\mathcal{M}_4$ generalizes
this solution to the case of the quadratic potential ($c\neq0$), while
$\mathcal{M}_2$ generalizes the fourth Appelrot class.

\begin{figure}[!ht]
  \centering
  \begin{minipage}[t]{0.32\textwidth}\centering\figplace{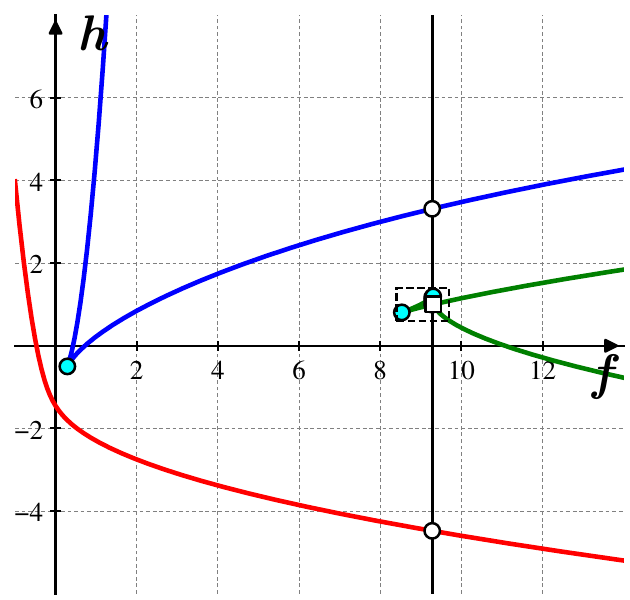}{width=\linewidth}\\(a)\end{minipage}\hfill
  \begin{minipage}[t]{0.32\textwidth}\centering\figplace{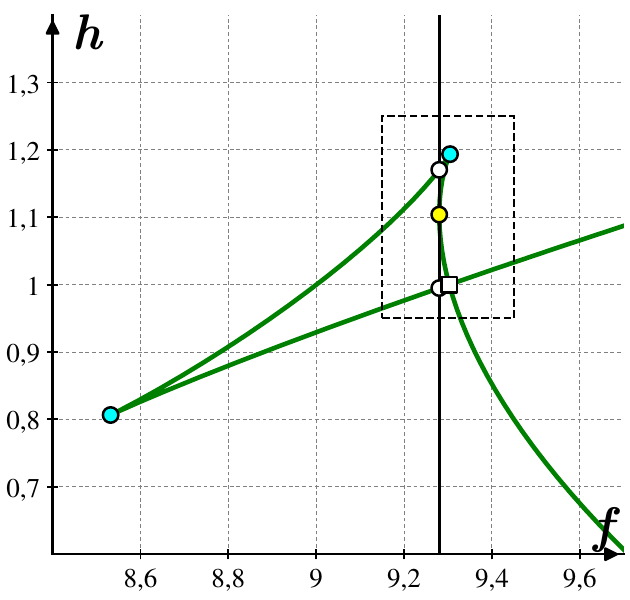}{width=\linewidth}\\(b)\end{minipage}\hfill
  \begin{minipage}[t]{0.32\textwidth}\centering\figplace{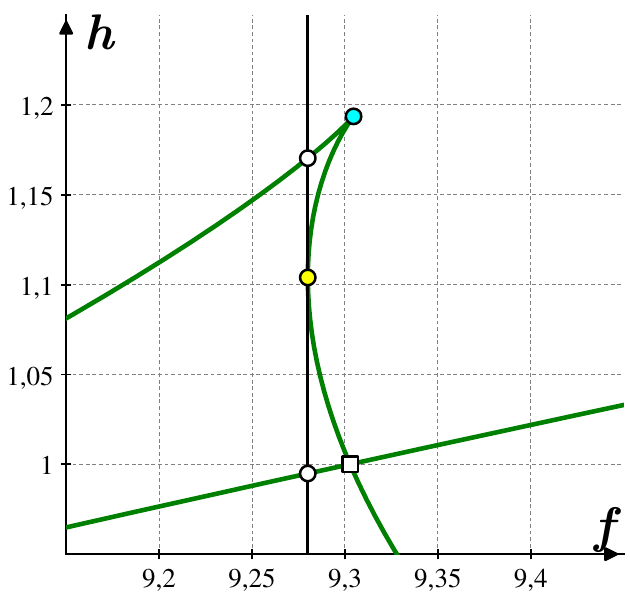}{width=\linewidth}\\(c)\end{minipage}\\[3mm]
  \hspace*{0.08\textwidth}\begin{minipage}[t]{0.38\textwidth}\centering\figplace{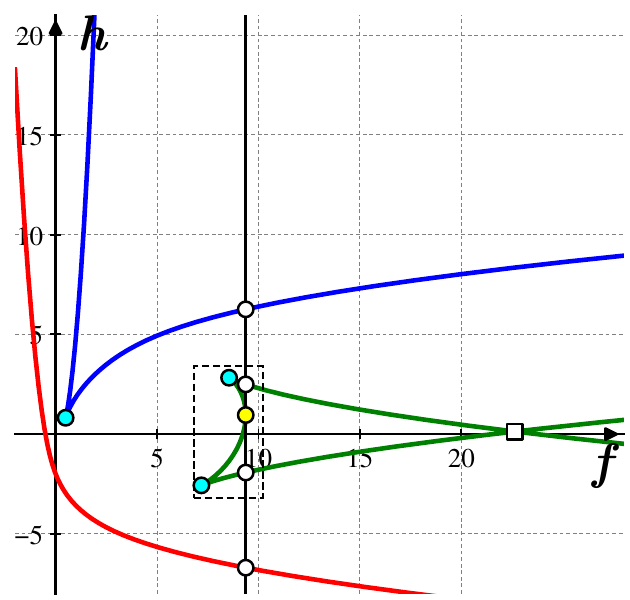}{width=\linewidth}\\(d)\end{minipage}\hfill
  \begin{minipage}[t]{0.38\textwidth}\centering\figplace{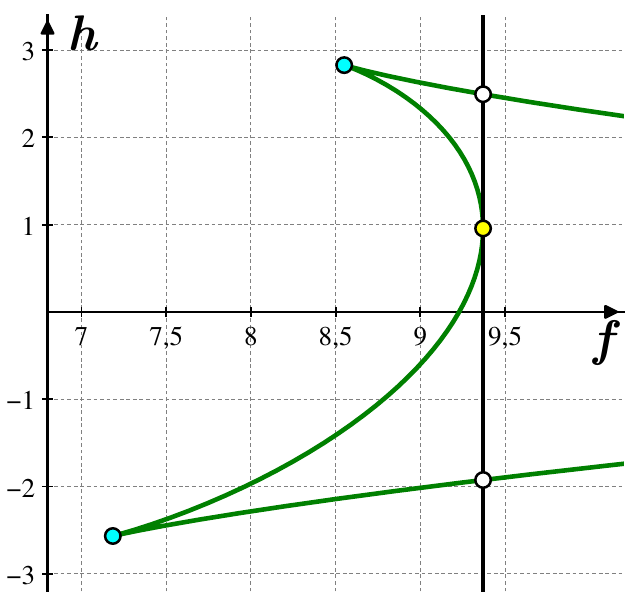}{width=\linewidth}\\(e)\end{minipage}\hspace*{0.08\textwidth}
  \caption{The discriminant set of the polynomial $\mathcal{R}(s)$ for the
  Kovalevskaya\,--\,Chaplygin\,--\,Yehia case with the center of mass off the
  axes of the quadratic potential ($a=1$, $c_4=\delta=0$): the line $\mathcal{D}_1$~\eqref{eq7_14} (black) and the curve
  $\mathcal{D}_2$~\eqref{eq7_15}, whose arcs correspond to the intervals of
  the parameter $x$ between the poles $x=4c$, $x=4c(\varepsilon^2-\gamma^2)/(\gamma^2+\varepsilon^2)$,
  $x=-4c$ (blue and red) and to $|x|>4|c|$ (green). Cyan points are the cusps of
  $\mathcal{D}_2$, yellow points are the points of tangency of
  $\mathcal{D}_1$ and $\mathcal{D}_2$, white circles are the points of
  intersection of $\mathcal{D}_1$ and $\mathcal{D}_2$, and white squares are
  the self-intersection points of $\mathcal{D}_2$; dashed rectangles show the enlarged fragments.
  (a)--(c): $\gamma=2.8$, $\varepsilon=1.2$, $c=-1.6$, $\lambda=0.05$;
  (d), (e): $\gamma=2.4$, $\varepsilon=1.9$, $c=-4.2$, $\lambda=0.05$.}
  \label{figKChY}
\end{figure}

\begin{figure}[!ht]
  \centering
  \hspace*{0.08\textwidth}\begin{minipage}[t]{0.38\textwidth}\centering\figplace{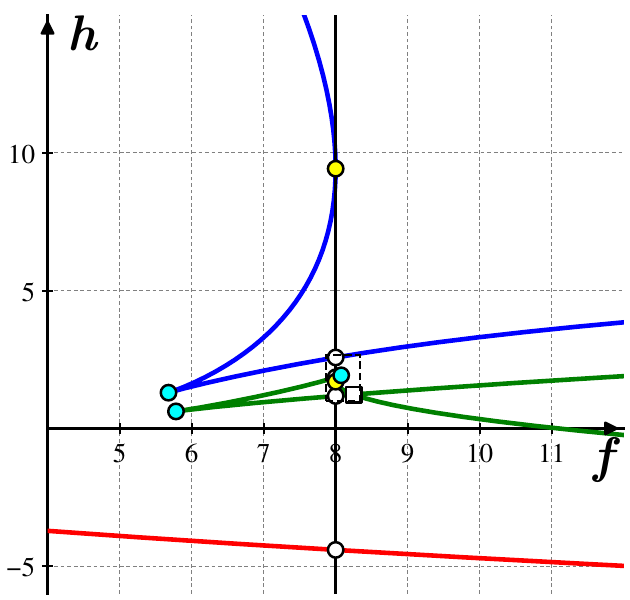}{width=\linewidth}\\(a)\end{minipage}\hfill
  \begin{minipage}[t]{0.38\textwidth}\centering\figplace{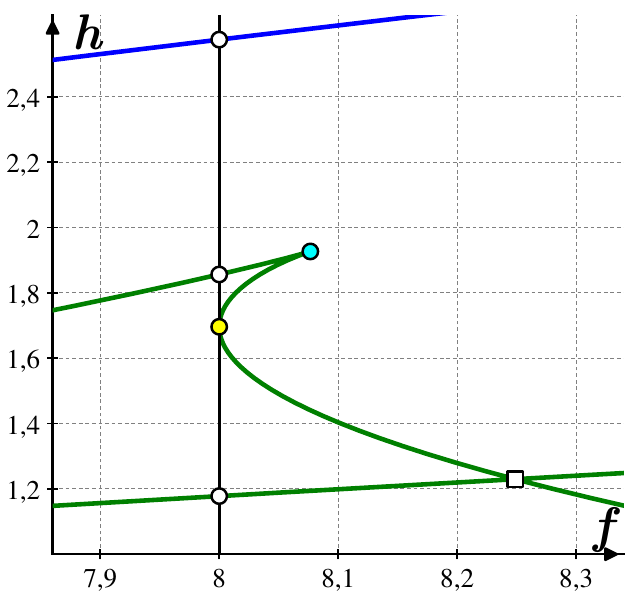}{width=\linewidth}\\(b)\end{minipage}\hspace*{0.08\textwidth}\\[3mm]
  \begin{minipage}[t]{0.32\textwidth}\centering\figplace{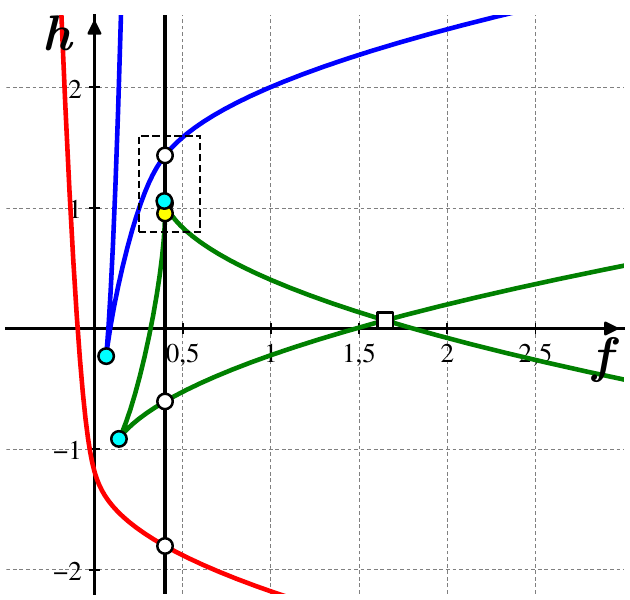}{width=\linewidth}\\(c)\end{minipage}\hfill
  \begin{minipage}[t]{0.32\textwidth}\centering\figplace{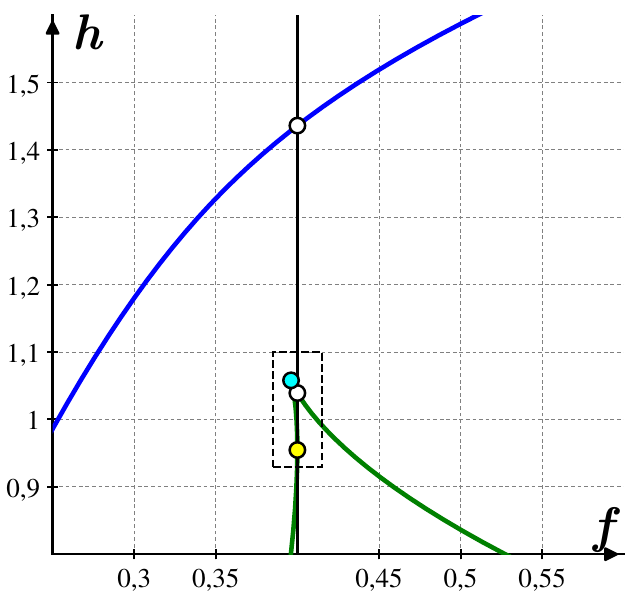}{width=\linewidth}\\(d)\end{minipage}\hfill
  \begin{minipage}[t]{0.32\textwidth}\centering\figplace{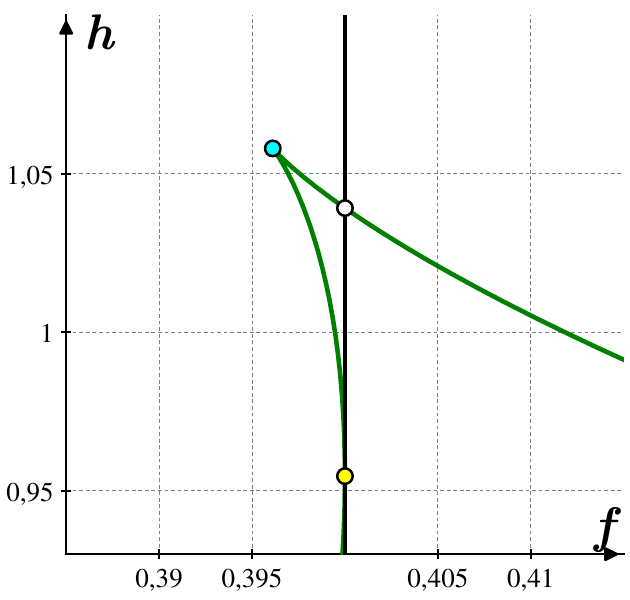}{width=\linewidth}\\(e)\end{minipage}
  \caption{The same as in Fig.~\ref{figKChY}:
  (a), (b): $\gamma=2.8$, $\varepsilon=0.4$, $c=-1.6$, $\lambda=0.61$;
  (c)--(e): $\gamma=0.6$, $\varepsilon=0.2$, $c=-1.2$, $\lambda=0.05$.}
  \label{figKChY2}
\end{figure}

\paragraph*{The center of mass off the axes of the quadratic potential.}
Now let the center of mass not lie on the axes of the quadratic potential,
while the quadratic part of the potential is still diagonal:
\begin{equation}\label{eq7_12}
    c_1 = \gamma, \qquad c_2 = \varepsilon, \qquad c_3 = c, \qquad c_4 = 0, \qquad \delta = 0, \qquad \lambda \neq 0, \qquad a = 1.
\end{equation}
In this case the identity $-4s\,{\mathcal R}(s)=w^2-a^4PQ$ of Section~2 takes
the form
\begin{equation}\label{eq7_13}
    \begin{aligned}
    -4s\,\mathcal{R}(s) &= \Bigl[ (\gamma^2 + \varepsilon^2)(s - \lambda^2) - 2s\bigl( f + 2h(\lambda^2 + s) + s^2 + \lambda^2 s \bigr) \Bigr]^2\\
        &\quad - (s + \lambda^2)^2 \bigl[ 4\gamma^2 \varepsilon^2 + (\gamma^2 - 4cs - \varepsilon^2)^2 \bigr].
    \end{aligned}
\end{equation}
The discriminant set, which contains the bifurcation diagram of the integral
map for the parameters~\eqref{eq7_12}, consists of the line
\begin{equation}\label{eq7_14}
    \mathcal{D}_1: \quad f = \gamma^2 + \varepsilon^2
\end{equation}
and of the curve $\mathcal{D}_2$, for which we give the rational
parametrization obtained from~\eqref{eq1_15} for the
parameters~\eqref{eq7_12}:
\begin{equation}\label{eq7_15}
  \begin{array}{l}
  \ds f(x)=\frac{\bigl[16 c^2 \lambda ^2+8 c \left(\gamma ^2-\varepsilon ^2\right)+x \left(2 \left(\gamma ^2+\varepsilon ^2\right)-\lambda ^2 x\right)\bigr]^2}{\left(16 c^2-x^2\right)^2}\\[5mm]
  \ds\qquad +\frac{1}{G_2(x)}\Bigl[G_1(x)^2
  -\frac{64 c^2 \gamma ^2 \varepsilon ^2 \lambda ^2 \left(16 c^2-x^2\right)}{G_1(x)} -\frac{16 c^2 \gamma ^2 \varepsilon ^2 \lambda ^4 \left(16 c^2-x^2\right)^2}{G_1(x)^2}\Bigr],\\[5mm]
  \ds h(x)=-\frac{\lambda ^2}{2}-\frac{2 \gamma ^2}{4 c-x}+\frac{2 \varepsilon ^2}{4 c+x}-\frac{c \left[\gamma ^2 (4 c+x)^2-\varepsilon ^2 (4 c-x)^2\right]}{G_2(x)} +\frac{8 c^2 \gamma ^2 \varepsilon ^2 \lambda ^2 \left(16 c^2-x^2\right)^2}{G_2(x)\, G_1(x)^2},\\[5mm]
  \ds s(x)=\frac{2 G_1(x)}{16 c^2-x^2},\qquad
  w(x)=\frac{G_2(x) \bigl[\lambda ^2 \left(16 c^2-x^2\right)+2 G_1(x)\bigr]}{\left(16 c^2-x^2\right)^2},
  \end{array}
\end{equation}
where
\begin{equation*}
G_1(x)=\gamma ^2 (4 c+x)-\varepsilon ^2 (4 c-x),\qquad
G_2(x)=\gamma ^2 (4 c+x)^2+\varepsilon ^2 (4 c-x)^2.
\end{equation*}
For plotting, it is convenient to use the parametrization obtained by the
change $x = 16c^2/t$; the corresponding branch is obtained for
$t \in (-4|c|, 4|c|)$:
\begin{equation}\label{eq7_16}
\begin{array}{l}
\ds f(t)=\frac{\bigl(32 c^3 \lambda ^2-2 c t \left[2 \left(\gamma ^2+\varepsilon ^2\right)+\lambda ^2 t\right]-t^2 \left(\gamma ^2-\varepsilon ^2\right)\bigr)^2}{4 c^2 \left(16 c^2-t^2\right)^2}\\[5mm]
\ds\qquad+\frac{1}{16 c^2 K_2(t)}\Bigl[16 c^2 K_1(t)^2+\frac{256 \gamma ^2 c^3 \varepsilon ^2 \lambda ^2 t \left(16 c^2-t^2\right)}{K_1(t)}-\frac{256 \gamma ^2 c^4 \varepsilon ^2 \lambda ^4 \left(16 c^2-t^2\right)^2}{K_1(t)^2}\Bigr],\\[5mm]
\ds h(t)=-\frac{\lambda ^2}{2}+\frac{t \left[4 c \left(\gamma ^2+\varepsilon ^2\right)+t \left(\gamma ^2-\varepsilon ^2\right)\right]}{2 c \left(16 c^2-t^2\right)}-\frac{c \left[\gamma ^2 (4 c+t)^2-\varepsilon ^2 (4 c-t)^2\right]}{K_2(t)}\\[5mm]
\ds\qquad+\frac{8 \gamma ^2 c^2 \varepsilon ^2 \lambda ^2 \left(16 c^2-t^2\right)^2}{K_2(t) \left[4 c \left(\gamma ^2+\varepsilon ^2\right)+t \left(\gamma ^2-\varepsilon ^2\right)\right]^2},
\end{array}
\end{equation}
where
$K_1(t)=\gamma ^2 (4 c+t)+\varepsilon ^2 (4 c-t)$ and
$K_2(t)=\gamma ^2 (4 c+t)^2+\varepsilon ^2 (4 c-t)^2$.
The discriminant set for this configuration is shown in Figs.~\ref{figKChY} and~\ref{figKChY2}.

\paragraph*{From the discriminant set to the bifurcation diagram.}
The discriminant set contains the bifurcation diagram $\Sigma$ of the momentum
map $\mathcal{F}=(H,F)$ restricted to the symplectic leaf $\Gamma=1$, $L=0$,
but, in general, does not coincide with it: some arcs of the discriminant
curves have no real critical points in their preimage (or no real points at
all). One of the possible ways to single out $\Sigma$ is based on the
singularities of rank zero, i.e., on the equilibria of the system on the leaf.
For the Hamiltonian~\eqref{eq1_1} the equilibria are found as follows. The
condition $\dot{\boldsymbol\alpha}=0$ means
$\partial H/\partial{\boldsymbol M}=\mu{\boldsymbol\alpha}$, i.e.,
\begin{equation}\label{eq7_17}
\boldsymbol\omega=\mu\,\boldsymbol\alpha,\qquad
\mu=-\frac{\lambda\alpha_3}{2-\alpha_3^2},
\end{equation}
where the value of $\mu$ follows from $L=0$, $\Gamma=1$. Then the condition
$\dot{\boldsymbol M}=0$ reduces to the collinearity
\begin{equation}\label{eq7_18}
\frac{\partial H}{\partial\boldsymbol\alpha}-\mu\boldsymbol M=\nu\,\boldsymbol\alpha,\qquad
\boldsymbol M=(2\omega_1,\,2\omega_2,\,\omega_3+\lambda),
\end{equation}
which, together with $\Gamma=1$, is a system of algebraic equations for
$\boldsymbol\alpha$. At each solution one checks that
$X_F=0$ (then the point is a singularity of rank zero of $\mathcal{F}$) and
determines its type from the eigenvalues of the linearization of $X_H$ on the
leaf: two pairs $\pm{\rm i}\,\omega_{1,2}$ give a nondegenerate point of type
center--center, a pair $\pm{\rm i}\,\omega$ and a pair $\pm\kappa$ give
center--saddle, two real pairs give saddle--saddle, and a quadruple
$\pm\kappa\pm{\rm i}\,\omega$ gives focus--focus. The images
$(f,h)=\mathcal{F}(P)$ of the rank-zero points are vertices of $\Sigma$: at a
center--center point two arcs of $\Sigma$ meet and bound the image of
$\mathcal{F}$ locally; at center--saddle and saddle--saddle points several
arcs of $\Sigma$ meet (as a rule, these are self-intersection points of the
discriminant curves or their points of intersection with each other); a
focus--focus point gives an isolated critical value inside the image. Since the set of real critical points over
an arc of the discriminant set can change only at its special points (cusps,
points of tangency and intersection, self-intersections and images of rank-zero
points), it suffices to check one point on each arc between consecutive
special points: if the system
\begin{equation}\label{eq7_19}
H=h,\qquad F=f,\qquad \Gamma=1,\qquad L=0,\qquad
{\rm rank}\,d\mathcal{F}\big|_{\Gamma=1,\,L=0}<2
\end{equation}
has no real solutions at this point, the whole arc is cut off. This procedure
is applied in Section~9 to the case $\delta<0$ (Fig.~\ref{figKChGYneg}).

\section{The Kovalevskaya\,--\,Chaplygin\,--\,Goryachev\,--\,Yehia Case}

The generalization of the integrable Kovalevskaya case to a potential with a
singularity was first obtained by D.\,N.\,Goryachev in
1916~\cite{Goryachev1916}. The addition of a constant gyrostatic momentum
directed along the axis of dynamical symmetry to the Kovalevskaya
configuration was considered in~\cite{Yehia1996}, where the additional
integral was also given. Therefore, it is appropriate to call this case the
Kovalevskaya\,--\,Chaplygin\,--\,Goryachev\,--\,Yehia case.

We consider the configuration in which the center of mass lies on an axis of
the quadratic potential, and both the gyrostatic momentum and the singular
term are present:
\begin{equation}\label{eq9_2}
    c_1 = \gamma, \qquad c_2 = 0, \qquad c_3 = c, \qquad c_4 = 0, \qquad \lambda \neq 0, \qquad \delta \neq 0, \qquad a = 1.
\end{equation}
The Lie\,--\,Poisson bracket in the variables $(\boldsymbol\omega,\boldsymbol\alpha)$
is given by the structure matrix~\eqref{intro_bracket_omega}, and the
Hamiltonian takes the form
\begin{equation}\label{eq9_4}
        H = \omega_1^2 + \omega_2^2 + \frac{1}{2}\omega_3^2+ \gamma\alpha_1+ c \left(\alpha_1^2 - \alpha_2^2\right)+ \delta\frac{ {\boldsymbol\alpha}^2}{\alpha_3^2}.
\end{equation}
The function $F$ is given by~\eqref{eq1_4a}. A direct computation of the
Poisson bracket of $H$ and $F$ yields
\begin{equation}\label{eq9_6}
    \{ F, H \} = 2L\, W,
\end{equation}
where $L$ is the area integral~\eqref{intro_casimir} and
\begin{equation}\label{eq9_7}
    \begin{array}{l}
        W = \ds \frac{2}{\alpha_3^3} \Bigl[
            \alpha_2 \bigl( -\gamma \delta \left( \alpha_1^2 + \alpha_2^2 \right)
                + 4 \alpha_1 \alpha_3^2 c \delta
                + 2 \alpha_1 \delta \omega_1^2
                + \alpha_3^4 c \gamma
                + \alpha_3^3 c \lambda \omega_1 \bigr) \\[3mm]
        \ds \quad + \omega_2 \left( \alpha_1 \alpha_3^3 c \lambda
            - 2 \omega_1 \left( \delta (\alpha_1 - \alpha_2)(\alpha_1 + \alpha_2) + \alpha_3^4 c \right) \right)
            - 2 \alpha_1 \alpha_2 \delta \omega_2^2 \Bigr].
    \end{array}
\end{equation}
Thus, on the zero level of the area integral ($\ell = 0$) the bracket
$\{F, H\}$ vanishes, which ensures integrability in quadratures.

\paragraph*{Discriminant surface.}
For the parameters~\eqref{eq9_2}, the identity
$-4s\,{\mathcal R}(s)=w^2-a^4PQ$ of Section~2 reads
\begin{equation}\label{eq9_9}
\begin{array}{l}
-4s\,\mathcal{R}(s)=\Bigl[\gamma^2\left(\delta-\lambda^2+s\right)-2s\bigl(-\delta^2+f+2h\left(\delta+\lambda^2+s\right)+s^2+\lambda^2(3\delta+s)\bigr)\Bigr]^2\\[2mm]
\qquad-\left(\gamma^2-4cs\right)^2\left(\lambda^4+2\lambda^2(s-\delta)+(\delta+s)^2\right).
\end{array}
\end{equation}
Solving system~\eqref{eq1_11} with this polynomial, we obtain an explicit
description of the discriminant surface. It consists of two components:
the line
\begin{equation}\label{eq9_10}
        \mathcal{D}_1:\quad\gamma^4+32c^3\left(\lambda^2-\delta\right)+4c\gamma^2\left(2h+\lambda^2\right)
        +8c^2\bigl[-\gamma^2-2\delta\left(\delta-3\lambda^2\right)+2f+4h\left(\delta+\lambda^2\right)\bigr]=0
\end{equation}
and the surface $\mathcal{D}_2$, which is conveniently represented in
parametric form:
\begin{equation}\label{eq9_11}
  \mathcal{D}_2:\left\{\begin{array}{l}
  \ds f(u)=\frac{\left(u^2-4 \delta  \lambda ^2\right)^2}{4 u^2}
   -\frac{4 \lambda ^2 \left[u^3 \left(\gamma ^2+4 c \delta \right)-\lambda ^2 u^2 \left(\gamma ^2+16 c \delta \right)+4 \delta  \lambda ^4 \left(\gamma ^2+4 c u\right)\right]}{\left(u-2 \lambda ^2\right)^2 \left(u^2-4 \delta  \lambda ^2\right)},\\[5mm]
  \ds h(u)=\delta +\frac{\lambda ^2}{2}-\frac{2 \delta  \lambda ^2}{u}-\frac{u}{2}+\frac{c \left(4 \delta  \lambda ^2+u^2\right)}{u^2-4 \delta  \lambda ^2}+\frac{2 \gamma ^2 \lambda ^2 u^2}{\left(u-2 \lambda ^2\right)^2 \left(u^2-4 \delta  \lambda ^2\right)}.
  \end{array}\right.
\end{equation}
Another parametrization of the surface $\mathcal{D}_2$, convenient for
constructing its real part, is
\begin{equation}\label{eq9_12}
  \mathcal{D}_2:\left\{
  \begin{array}{l}
  \ds f(x)=\gamma ^2+4 \delta  (4 c+\delta )-2 \delta  \lambda ^2+\frac{1}{4} \left(\delta +\lambda ^2+x\right)^2
   -\frac{4 \delta  \left(4 c x-\gamma ^2\right) \left[\lambda ^2 (x-3 \delta )+(\delta +x)^2\right]}{x \left[\lambda ^4+2 \lambda ^2 (x-\delta )+(\delta +x)^2\right]}\\[5mm]
  \ds \qquad +4 \delta ^2 \left[\frac{\gamma ^2 \left(-\delta +3 \lambda ^2+2 x\right)}{x \left(-\delta +\lambda ^2+x\right)^2}-\frac{(\delta +x) \left(\delta +2 \lambda ^2+x\right)}{\left(\delta +\lambda ^2+x\right)^2}\right],\\[5mm]
  \ds h(x)=-c-\frac{3 \delta }{2}+\frac{2 \delta  (\delta +x)}{\delta +\lambda ^2+x}-\frac{x}{2}
  -\frac{8 c \delta  \lambda ^2}{\lambda ^4+2 \lambda ^2 (x-\delta )+(\delta +x)^2}\\[5mm]
  \ds\qquad-\frac{2 \gamma ^2 \delta  \left(\delta +\lambda ^2+x\right)^2}{\left(-\delta +\lambda ^2+x\right)^2 \left[\lambda ^4+2 \lambda ^2 (x-\delta )+(\delta +x)^2\right]}.
  \end{array}\right.
\end{equation}
In the parametrizations~\eqref{eq9_11} and~\eqref{eq9_12}, the parameters
$u$ and $x$ play the role of the constants of partial integrals in the
critical subsystem corresponding to the surface of multiple roots
$\mathcal{D}_2$.

\begin{figure}[!ht]
  \centering
  \begin{minipage}[t]{0.48\textwidth}\centering\figplace{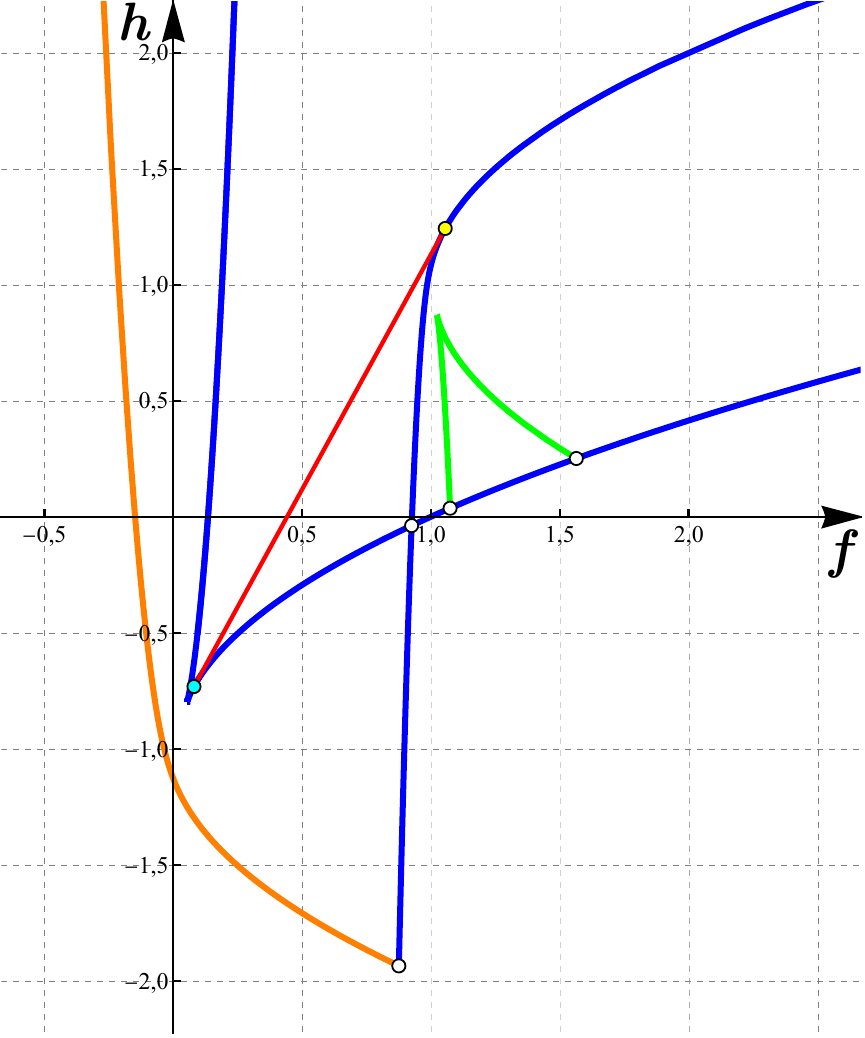}{width=\linewidth}\\(a)\end{minipage}\hfill
  \begin{minipage}[t]{0.48\textwidth}\centering\figplace{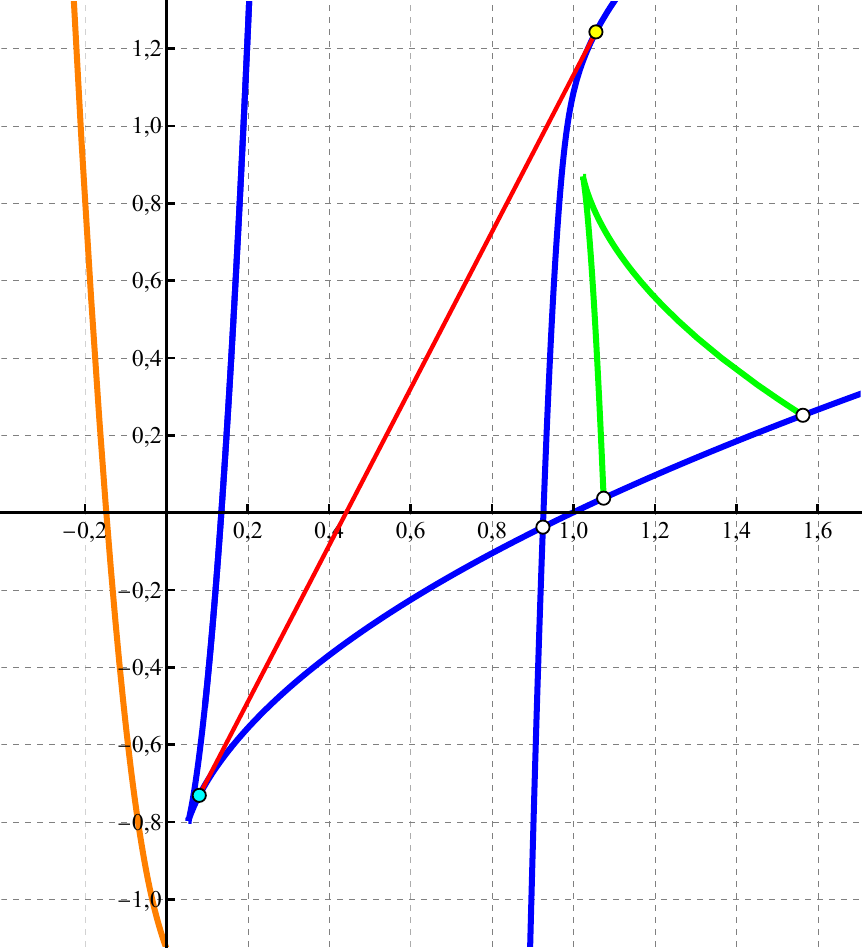}{width=\linewidth}\\(b)\end{minipage}
  \caption{The discriminant set of the Kovalevskaya\,--\,Chaplygin\,--\,Goryachev\,--\,Yehia case for $a=1$, $\gamma=-1$, $c=-1$, $c_2=c_4=0$, $\lambda=0.05$, $\delta=0.0007$ (a) and its enlarged fragment (b).}
  \label{figKChGY}
\end{figure}

Substituting the parametrization~\eqref{eq9_11} into the equation of the
line $\mathcal{D}_1$, we obtain
\begin{equation}\label{eq9_18}
\frac{\left[u^4-4 \lambda ^2 u^2 (u+\delta -4 c)+4 \lambda ^4 u (u+4 \delta)-16 \delta  \lambda ^6\right] \left[\gamma ^2 u-2 c (u-2 \delta ) \left(u-2 \lambda ^2\right)\right]^2}{u^2 \left(u-2 \lambda ^2\right)^2 \left(u^2-4 \delta  \lambda ^2\right)}=0.
\end{equation}
Hence the curves $\mathcal{D}_1$ and $\mathcal{D}_2$ are tangent (in the
plane of the constants $f,h$) when
\begin{equation}\label{eq9_19}
 \gamma ^2 u-2 c (u-2 \delta ) \left(u-2 \lambda ^2\right)=0,
 \quad\text{i.e.,}\quad
  u_{1,2}=\frac{\gamma ^2+4 c \left(\delta +\lambda ^2\right)\pm\sqrt{\left[\gamma ^2+4 c \left(\delta +\lambda ^2\right)\right]^2-64 c^2 \delta  \lambda ^2}}{4 c}.
\end{equation}
These values of the parameter correspond to the points of tangency
$P_{1,2}=(f,h)$ of the curves $\mathcal{D}_1$ and $\mathcal{D}_2$:
\begin{equation}\label{eq9_20}
\begin{array}{l}
\ds P_1 = \Bigl(F_0 + \frac{\gamma^2 + 4cS}{2\gamma^2}A,\; H_0 - \frac{c}{\gamma^2}A\Bigr),\qquad
P_2 = \Bigl(F_0 - \frac{\gamma^2 + 4cS}{2\gamma^2}A,\; H_0 + \frac{c}{\gamma^2}A\Bigr),\\[5mm]
\ds F_0 = \frac{\gamma^6 + 8c\gamma^4S + 128c^4DS + 8c^2\gamma^4 + 16c^2\gamma^2D^2 + 64c^3\gamma^2D}{16c^2\gamma^2},\qquad
H_0 = -\frac{\gamma^2}{4c} - \frac{\lambda^2}{2} - \frac{4c^2D}{\gamma^2},
\end{array}
\end{equation}
where $D = \delta - \lambda^2$, $S = \delta + \lambda^2$,
$A = \sqrt{\gamma^4 + 16c^2D^2 + 8c\gamma^2S}$. The discriminant set for
$\gamma=-1$, $c=-1$, $\lambda=0.05$, $\delta=0.0007$ is shown in
Fig.~\ref{figKChGY}; the segment of the line $\mathcal{D}_1$ between the
points $P_1\approx(1.055,\,1.243)$ and $P_2\approx(0.081,\,-0.731)$ is clearly
seen.

\paragraph*{Critical subsystem for $\mathcal{D}_1$.}
Let us present the critical subsystem corresponding to the line
$\mathcal{D}_1$. For the parameters~\eqref{eq9_2}, consider the function
\begin{equation}\label{eq9_13}
\begin{array}{l}
    F_R = \Bigl[4 c \Bigl(\omega_1^2 + \omega_2^2+\lambda \omega_3+\delta\dfrac{{\boldsymbol\alpha}^2}{\alpha_3^2}\Bigr)
          + (2 c\alpha_1 + \gamma)^2 + 4 c^2\left(\alpha_2^2 - 1\right)\Bigr]^2\\[4mm]
    \qquad + 4 c \Bigl[ 4c \omega_1 \alpha_3 + \gamma \left(\omega_3+\lambda\right)-2 \lambda (\gamma+2 c\alpha_1) \Bigr]^2.
\end{array}
\end{equation}
The integral $F_R$ is not independent: it is expressed in terms of the
integrals $H$, $F$ and $L$ by the identity
\begin{equation}\label{eq9_14}
\begin{array}{l}
    F_R = 8 c\left[\gamma ^2+4 c \left(\delta +\lambda ^2\right)\right]H
          - 16 c^2 \bigl[\delta(2 c+\delta )-\lambda ^2 (2 c+3 \delta)-F\bigr]
     + \gamma ^2 \left[\gamma ^2+4 c \left(\lambda ^2-2 c\right)\right] \\[3mm]
    \ds\qquad + \frac{32 c^2 L}{\alpha_3^2}\,
     \bigl[\delta  \left(2 \alpha_1 \omega _1+2 \alpha_2 \omega _2-\alpha_3 (\omega_3+\lambda)\right)
          + 2 \alpha_3^2 \left(\gamma\omega_1-c \lambda\alpha_3\right)\bigr],
\end{array}
\end{equation}
so that on the level $\ell=0$ the equality $F_R=0$ is exactly the equation of
the line $\mathcal{D}_1$.

\begin{teo}\label{thmM}
The set $\mathcal{M}$ defined by the system of equations
\begin{equation}\label{eq9_15}
  Z_1=0,\qquad  Z_2=0,
\end{equation}
where
\begin{equation}\label{eq9_16}
\begin{array}{l}
    Z_1 = 4 c \Bigl(\omega_1^2 + \omega_2^2+\lambda \omega_3+\delta\dfrac{{\boldsymbol\alpha}^2}{\alpha_3^2}\Bigr)
          + (2 c\alpha_1 + \gamma)^2 + 4 c^2\left(\alpha_2^2 - 1\right),\\[4mm]
    Z_2 = 4 c  \omega_1 \alpha_3 + \gamma \left(\omega_3+\lambda\right)-2 \lambda (\gamma+2 c\alpha_1),
\end{array}
\end{equation}
is an invariant submanifold of the system with the Hamiltonian~\eqref{eq9_4}
on the level $\Gamma=1$, $L=0$.
\end{teo}

\begin{proofn}
A direct computation of the Poisson brackets~\eqref{intro_bracket_M} gives
$$
\{Z_1, H\} = -4 c \alpha_2 Z_2,\qquad
\{Z_2, H\} = \alpha_2 Z_1 - 4 c \omega_2 L  + 4c^2\alpha_2(1 - \Gamma).
$$
Along the trajectories of system~\eqref{eq1_01} we have
$\dot Z_i=\{H,Z_i\}=-\{Z_i,H\}$, $i=1,2$.
Taking into account the geometric integral $\Gamma=1$, the zero value of the
area integral $L=\ell=0$ and the relations $Z_1=Z_2=0$ defining the set
$\mathcal M$, we obtain $\dot Z_1=\dot Z_2=0$. 
\end{proofn}

Note that $F_R=Z_1^2+4cZ_2^2$. For $c>0$ the function $F_R$ is nonnegative
and vanishes exactly on $\mathcal M$; accordingly, for $c>0$ the solutions
lying on $\mathcal M$ are of elliptic type (stable periodic motions from
which two-dimensional Liouville tori are ``born''), whereas for $c<0$ they are
of hyperbolic type (unstable motions participating in bifurcations of
Liouville tori). On $\mathcal M$ the
equations of motion are integrated explicitly: all phase variables are
expressed algebraically in terms of one auxiliary variable whose time
dependence is given by an elliptic quadrature~\cite{RyabovMZ2027}.

\begin{figure}[!ht]
  \centering
  \begin{minipage}[t]{0.32\textwidth}\centering\figplace{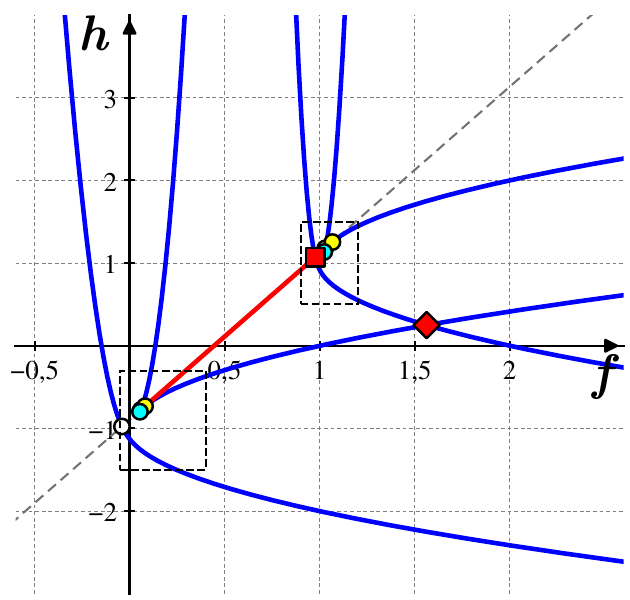}{width=\linewidth}\\(a)\end{minipage}\hfill
  \begin{minipage}[t]{0.32\textwidth}\centering\figplace{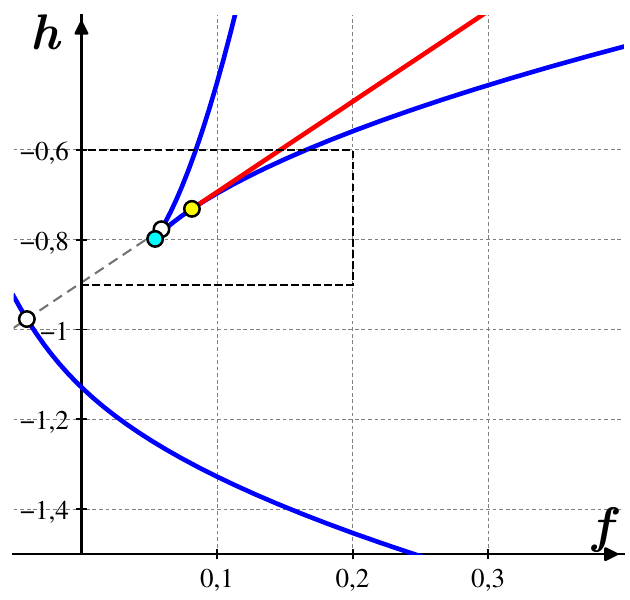}{width=\linewidth}\\(b)\end{minipage}\hfill
  \begin{minipage}[t]{0.32\textwidth}\centering\figplace{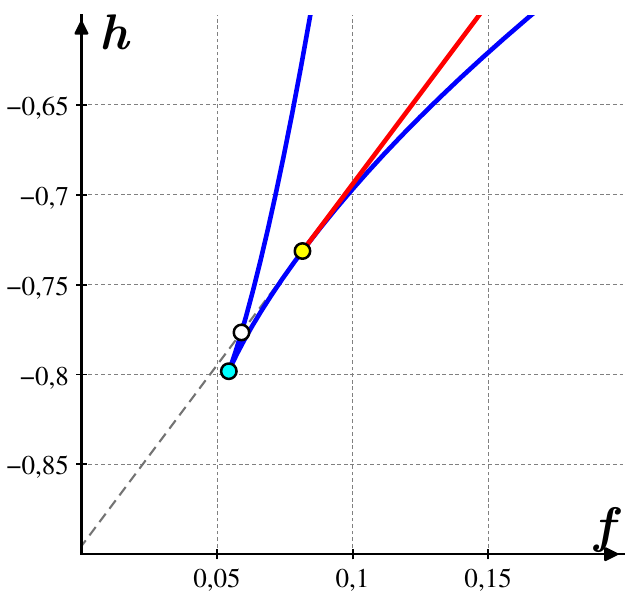}{width=\linewidth}\\(c)\end{minipage}\\[3mm]
  \hspace*{0.08\textwidth}\begin{minipage}[t]{0.38\textwidth}\centering\figplace{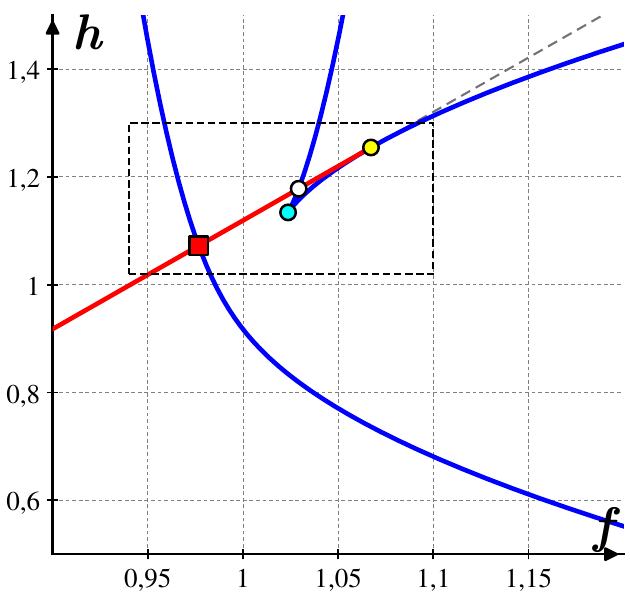}{width=\linewidth}\\(d)\end{minipage}\hfill
  \begin{minipage}[t]{0.38\textwidth}\centering\figplace{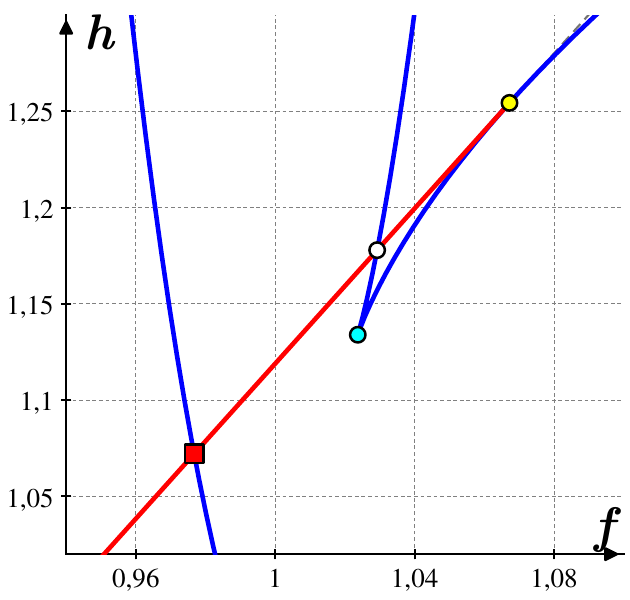}{width=\linewidth}\\(e)\end{minipage}\hspace*{0.08\textwidth}
  \caption{The bifurcation diagram of the Kovalevskaya\,--\,Chaplygin\,--\,Goryachev\,--\,Yehia
  case for $a=1$, $\gamma=-1$, $c=-1$, $c_2=c_4=0$, $\lambda=0.05$, $\delta=-0.0007$
  (a) and its enlarged fragments: (b), (d) are the dashed rectangles in (a), (c) is the
  dashed rectangle in (b), (e) is the dashed rectangle in (d). The curve
  $\mathcal{D}_2$~\eqref{eq9_11} (blue) and the segment $[P_2,P_1]$ of the line
  $\mathcal{D}_1$~\eqref{eq9_10} (red) form the bifurcation diagram; the parts of
  $\mathcal{D}_1$ cut off by the absence of real critical points are shown by dashed
  lines. Red diamond: image of the center--saddle equilibria; red square: image of the
  saddle--saddle equilibria. Cyan points are cusps, yellow points are the points of
  tangency $P_{1,2}$, white circles are the points of intersection of $\mathcal{D}_1$
  and $\mathcal{D}_2$.}
  \label{figKChGYneg}
\end{figure}

\paragraph*{The bifurcation diagram for $\delta<0$.}
For $\delta<0$ the singular term of the potential is unbounded below as
$\alpha_3\to0$ (the noncompact case). We apply the procedure of Section~8 to
the parameters $\gamma=-1$, $c=-1$, $\lambda=0.05$, $\delta=-0.0007$, which
differ from those of Fig.~\ref{figKChGY} only by the sign of $\delta$. On the
leaf $\Gamma=1$, $L=0$ equations~\eqref{eq7_17}, \eqref{eq7_18} have six
solutions, and at all of them $X_F=0$:
\begin{itemize}
\item two points with $\alpha_2=0$, $\alpha_1\approx-0.4986$,
$\alpha_3\approx\pm0.8668$, of type center--saddle; their common image is
$(f,h)\approx(1.5627,\,0.2498)$, a self-intersection point of $\mathcal{D}_2$;
\item four points with $\alpha_1=-\gamma/(4c)=-1/4$,
$\alpha_2\approx\pm0.9545$, $\alpha_3\approx\pm0.1627$, of type
saddle--saddle; their common image is $(f,h)\approx(0.9767,\,1.0721)$, a point
of intersection of $\mathcal{D}_1$ and $\mathcal{D}_2$.
\end{itemize}
For comparison, for $\delta=0.0007$ the same computation gives two pairs of
center--center points, whose images are $(0.8754,\,-1.9351)$ and
$(1.0743,\,0.0373)$, and a pair of center--saddle points, whose image is
$(1.5638,\,0.2517)$; the saddle--saddle points are absent. The check of system~\eqref{eq7_19} on the arcs between the
special points shows that all arcs of $\mathcal{D}_2$ in the window of
Fig.~\ref{figKChGYneg} carry real critical points, whereas on the line
$\mathcal{D}_1$ only the segment between the points of tangency
$P_2\approx(0.0815,\,-0.7313)$ and $P_1\approx(1.0672,\,1.2544)$ given
by~\eqref{eq9_20} belongs to $\Sigma$. This segment is exactly the image of the
critical set $\mathcal{M}$ of Theorem~\ref{thmM}: on $\mathcal{M}$ the energy
takes the values $h\in[-0.7313,\,1.2544]$. The remaining parts of the line
$\mathcal{D}_1$ have no real critical points in their preimage and are cut
off (dashed lines in Fig.~\ref{figKChGYneg}). For $\delta=0.0007$ the same
check gives the segment $[P_2,P_1]$ with $h\in[-0.7312,\,1.2431]$ seen in
Fig.~\ref{figKChGY}.

\paragraph*{The case $\mathcal{D}_1$: the center of mass on an arbitrary axis of the quadratic potential.}
Theorem~\ref{thmM} is stated for $c_2=c_4=0$. Let us show that it extends to
the whole family satisfying condition~\eqref{eq1_16} of Section~2,
\begin{equation}\label{eq9_21}
(c_1^2-c_2^2)\,c_4=2c_1c_2c_3,\qquad c_1^2+c_2^2\neq0,\qquad a=1,
\end{equation}
with arbitrary $\lambda$ and $\delta$. As noted in the Introduction (item~3),
condition~\eqref{eq9_21} means that the vector $(c_1,c_2,0)$ is directed along
one of the axes of the quadratic potential. Put
$\rho=\sqrt{c_1^2+c_2^2}$ and rotate the body frame about the axis of symmetry
so that this vector becomes the first axis:
\begin{equation}\label{eq9_22}
\alpha_1'=\frac{c_1\alpha_1+c_2\alpha_2}{\rho},\quad
\alpha_2'=\frac{c_1\alpha_2-c_2\alpha_1}{\rho},\quad
M_1'=\frac{c_1M_1+c_2M_2}{\rho},\quad
M_2'=\frac{c_1M_2-c_2M_1}{\rho},
\end{equation}
$\alpha_3'=\alpha_3$, $M_3'=M_3$. This rotation preserves the
bracket~\eqref{intro_bracket_M} and the Casimir functions $\Gamma$, $L$, and
the complex parameters $c_1-{\rm i}\,c_2$ and $c_3-{\rm i}\,c_4$ are multiplied
by $(c_1+{\rm i}\,c_2)/\rho$ and $(c_1+{\rm i}\,c_2)^2/\rho^2$, respectively.
Hence in the new variables
$c_1'=\rho$, $c_2'=0$, $c_4'=\bigl[(c_1^2-c_2^2)c_4-2c_1c_2c_3\bigr]/\rho^2=0$ by~\eqref{eq9_21}, and
\begin{equation}\label{eq9_23}
c_3'=\mu,\qquad
\mu=\frac{(c_1^2-c_2^2)\,c_3+2c_1c_2c_4}{c_1^2+c_2^2}
\quad\Bigl(=\frac{(c_1^2+c_2^2)\,c_4}{2c_1c_2}\ \text{ for } c_1c_2\neq0\Bigr),
\qquad \mu^2=c_3^2+c_4^2 .
\end{equation}
Thus the system reduces to the case~\eqref{eq9_2} with $\gamma=\rho$ and
$c=\mu$. In particular, the polynomial ${\mathcal R}(s)$ depends on the
parameters $c_1,\dots,c_4$ only through $c_1^2+c_2^2$,
$(c_1^2-c_2^2)c_3+2c_1c_2c_4$ and $c_3^2+c_4^2$, i.e., through $\gamma^2=\rho^2$,
$\gamma^2c=\rho^2\mu$ and $c^2=\mu^2$; therefore, all the results of this
section concerning the discriminant surface remain valid after the
replacement $\gamma^2\to c_1^2+c_2^2$, $c\to\mu$. Rewriting the functions of
Theorem~\ref{thmM} in the original variables (and multiplying $Z_2$ by $\rho$
to get rid of the radical), we obtain the following statement.

\begin{cor}\label{corD1}
Let condition~\eqref{eq9_21} hold, and let $\mu$ be given by~\eqref{eq9_23}.
Then the set $\mathcal{M}_{\mathcal{D}_1}=\{Y_1=0,\ Y_2=0\}$, where
\begin{equation}\label{eq9_24}
\begin{array}{l}
Y_1=4\mu\Bigl(\omega_1^2+\omega_2^2+\lambda\omega_3+\delta\dfrac{{\boldsymbol\alpha}^2}{\alpha_3^2}
+c_1\alpha_1+c_2\alpha_2\Bigr)+4\mu^2\left(\alpha_1^2+\alpha_2^2-1\right)+c_1^2+c_2^2,\\[4mm]
Y_2=4\mu\alpha_3\left(c_1\omega_1+c_2\omega_2\right)+\left(c_1^2+c_2^2\right)\left(\omega_3-\lambda\right)
-4\lambda\mu\left(c_1\alpha_1+c_2\alpha_2\right),
\end{array}
\end{equation}
is an invariant submanifold of the system with the Hamiltonian~\eqref{eq1_1}
on the level $\Gamma=1$, $L=0$. Moreover,
\begin{equation}\label{eq9_25}
\begin{array}{l}
\{Y_1,H\}=\dfrac{4\mu}{c_1^2+c_2^2}\,(c_2\alpha_1-c_1\alpha_2)\,Y_2,\\[4mm]
\{Y_2,H\}=(c_1\alpha_2-c_2\alpha_1)\,Y_1-4\mu\,(c_1\omega_2-c_2\omega_1)\,L
+4\mu^2(c_1\alpha_2-c_2\alpha_1)(1-\Gamma),
\end{array}
\end{equation}
and on the level $\Gamma=1$, $L=0$
\begin{equation}\label{eq9_26}
Y_1^2+\frac{4\mu}{c_1^2+c_2^2}\,Y_2^2=
\Bigl.\Phi(f,h)\Bigr|_{f=F,\ h=H},
\end{equation}
where $\Phi(f,h)$ is the left-hand side of~\eqref{eq9_10} with $\gamma^2$
replaced by $c_1^2+c_2^2$ and $c$ replaced by $\mu$:
\begin{equation}\label{eq9_27}
\begin{array}{l}
\Phi(f,h)=\left(c_1^2+c_2^2\right)^2+32\mu^3\left(\lambda^2-\delta\right)+4\mu\left(c_1^2+c_2^2\right)\left(2h+\lambda^2\right)\\[2mm]
\qquad+8\mu^2\bigl[-(c_1^2+c_2^2)-2\delta\left(\delta-3\lambda^2\right)+2f+4h\left(\delta+\lambda^2\right)\bigr].
\end{array}
\end{equation}
Accordingly, $\mathcal{M}_{\mathcal{D}_1}$ lies over the line
$\mathcal{D}_1:\ \Phi(f,h)=0$ of the discriminant surface.
\end{cor}

For $c_2=c_4=0$ we have $\mu=c_3=c$, $Y_1=Z_1$, $Y_2=\gamma Z_2$ (for
$\gamma>0$), and Corollary~\ref{corD1} turns into Theorem~\ref{thmM}
and~\eqref{eq9_14}. For $c_1c_2\neq0$, multiplying~\eqref{eq9_26} by
$c_1^3c_2^3$ and using~\eqref{eq9_23}, we obtain the equivalent form
$$
c_1^2c_2^2\bigl(c_1c_2\,Y_1^2+2c_4\,Y_2^2\bigr)=(c_1^2+c_2^2)^2\,\Psi(F,H),
$$
where
$$
\begin{array}{l}
\Psi(f,h)=c_1^3c_2(c_2^2-2c_4^2)+4c_2^2c_4^3(\lambda^2-\delta)
+2c_1^2c_4\bigl[c_2^2(2h+\lambda^2)+2c_4^2(\lambda^2-\delta)\bigr]\\[2mm]
\qquad+2c_1c_2c_4^2\bigl[2f-c_2^2-2\delta(\delta-3\lambda^2)+4h(\delta+\lambda^2)\bigr]
\end{array}
$$
is the polynomial whose zero set is the line $\mathcal{D}_1$ obtained directly
from~\eqref{eq1_15} under condition~\eqref{eq1_16}. The coefficients of both
squares do not depend on the phase variables. As in Theorem~\ref{thmM}, the
sign of $\mu$ distinguishes the elliptic ($\mu>0$) and hyperbolic ($\mu<0$)
types of the motions on $\mathcal{M}_{\mathcal{D}_1}$, and these motions are
integrated in elliptic quadratures by the formulas of Section~6
and~\cite{RyabovMZ2027} written in the rotated variables~\eqref{eq9_22}.

\section{Conclusions}

In this paper the discriminant surface of the spectral curve of the
Kovalevskaya\,--\,Chaplygin\,--\,Goryachev\,--\,Yehia family at zero area
constant has been studied, and critical subsystems corresponding to its
components have been singled out. The main results are as follows.

1. An explicit parametrization of the discriminant surface is obtained
(Theorem~\ref{thmSigma}): its nontrivial part is the image of the elliptic
curve~\eqref{eq1_12} under the map~\eqref{eq1_15}. The exceptional
cases~\eqref{eq1_16} and~\eqref{eq1_17}, in which this curve degenerates, are
indicated.

2. The known particular cases (Kovalevskaya, Kovalevskaya\,--\,Yehia,
Goryachev\,--\,Chaplygin, Kovalevskaya\,--\,Chaplygin~I and~II) are treated in
a unified way, and their known bifurcation diagrams are recovered from the
parametrization of the discriminant set.

3. In the Kovalevskaya\,--\,Chaplygin\,--\,Yehia case with the center of mass
on an axis of the quadratic potential, critical subsystems
$\mathcal{M}_1$--$\mathcal{M}_4$ over all four components
$\mathcal{D}_1$--$\mathcal{D}_4$ of the discriminant set are found and
integrated in elliptic quadratures. The subsystem $\mathcal{M}_4$ is obtained by
P.\,V.~Kharlamov's method (Proposition~\ref{prpM4}); for $c=0$ it turns into
the solution of E.\,I.~Kharlamova and P.\,V.~Kharlamov.

4. In the Kovalevskaya\,--\,Chaplygin\,--\,Goryachev\,--\,Yehia case an
invariant manifold $\mathcal{M}$ of critical points over the component
$\mathcal{D}_1$ is found (Theorem~\ref{thmM}); the identity
$F_R=Z_1^2+4cZ_2^2$ determines the type (elliptic or hyperbolic) of the
motions on it, and Corollary~\ref{corD1} extends this result to an arbitrary
position of the center of mass on an axis of the quadratic potential. A
procedure for selecting the bifurcation diagram from the discriminant set by
means of the singularities of rank zero is described and applied to the
noncompact case $\delta<0$.

Several problems remain open: the invariant relations and quadratures for the
critical subsystems over the curve $\mathcal{D}_2$ of Section~8 (the center of
mass off the axes of the quadratic potential) and over the surface
$\mathcal{D}_2$ of Section~9; the analysis of the family for parameters in
general position; the proof that the subsystems found exhaust the critical
points over the corresponding components, and hence the complete description
of the bifurcation diagrams; and the study of the bifurcations of Liouville tori
(of cylinders in the noncompact case) and of the corresponding topological
invariants.

\section*{Funding}
This work was supported by the Russian Science Foundation (project
no.\,25-21-00086) and carried out at the Moscow Institute of Physics and
Technology (National Research University).

\section*{Conflict of interest}
The authors declare that they have no conflicts of interest.

\end{document}